\documentclass[12pt,a4paper]{article}

\usepackage{amsmath,amssymb}
\usepackage{multirow}
\usepackage{geometry}
\usepackage{hyperref}
\usepackage{xcolor}
\usepackage{booktabs}
\usepackage{bm}
\usepackage{mathtools}
\usepackage{graphicx}
\usepackage{authblk}
\usepackage{cite}

\hypersetup{colorlinks=true,linkcolor=blue!70!black,citecolor=green!50!black,urlcolor=blue}

\newcommand{\MBH}{M_{\rm BH}}

\newcommand{\rISCO}{r_{\rm ISCO}}
\newcommand{\jISCO}{\bar{j}_{\rm ISCO}}
\newcommand{\eISCO}{\bar{e}_{\rm ISCO}}
\newcommand{\sbar}{\bar{s}}
\newcommand{\jbar}{\bar{j}}
\newcommand{\ebar}{\bar{e}}

\newcommand{\arcsinh}{\operatorname{arcsinh}}

\title{Black holes in dark matter halos:\\ what a spinning particle sees}
\author{S.~Bravo Medina\thanks{Corresponding author:
  \href{mailto:sergiobravom@javeriana.edu.co}{sergiobravom@javeriana.edu.co};
  ORCID \href{https://orcid.org/0000-0003-4399-1281}{0000-0003-4399-1281}}\ }
\author{N.~Velandia S.J.\thanks{\href{mailto:navelandia@javeriana.edu.co}{navelandia@javeriana.edu.co};
  ORCID \href{https://orcid.org/0000-0001-7322-4572}{0000-0001-7322-4572}}}
\affil{Departamento de F\'isica, Pontificia Universidad Javeriana,\\ Cra.\ 7 No.\ 40-62, Bogot\'a, Colombia}
\date{\today}

\begin{document}
\maketitle

\begin{abstract}
A Schwarzschild black hole can be embedded in a dark matter halo in several
ways, and the resulting spacetimes differ even for the same seed profile.
Which observables tell them apart? To first
order in the halo mass, the energy, angular momentum, frequency and marginally
stable radius of circular geodesics depend on the time-time metric component
alone, fixed, up to a constant clock normalisation, by a single kernel
built from the enclosed mass and the radial stress. Horizon-pinned
rotation-curve metrics and Einstein clusters whose mass is suppressed at the
horizon share this kernel and are indistinguishable by these quantities, although
their sources differ. A gyroscope on the same orbits tells them apart: for vanishing radial stress its geodetic precession is exactly the
Schwarzschild one with the enclosed mass in place of the black-hole mass,
whereas rotation-curve metrics imprint the halo potential. The same split
appears in the spin--halo term of the innermost stable circular orbit (ISCO)
of a spinning test body. It obeys a formula valid for any profile and
embedding, which coincides with the circular limit of a recent
eccentric-orbit result. In the consistent embedding it
reduces, for a smooth, broad halo, to a local law set by the density at
the ISCO, whereas rotation-curve metrics keep a long-range coupling. At fixed
mass profile, the radial stresses that cancel the geodesic and the spin--halo
shifts generally differ, even for sources satisfying the weak and null energy
conditions. The formulas apply to any static, spherically symmetric deformation of
Schwarzschild.
\end{abstract}

\section{Introduction}

\subsection{Two Approaches to Black Holes in Dark Matter Halos}
\label{sec:two_approaches}

Since the first direct detections of gravitational waves, the community has
increasingly turned to the question of what the environment of a black hole
does to the signals we hope to measure. Extreme-mass-ratio inspirals, a prime
target of the future low-frequency observatories, are sensitive precisely to
the galactic surroundings of the central hole
\cite{CardosoEMRI2022,Speeney2024}, and so the orbital dynamics of a small
body (including its spin, which obeys the Mathisson--Papapetrou--Dixon (MPD)
equations \cite{Mathisson1937,MPD_Papapetrou,Dixon1970,Tulczyjew}, whose numerical integration in
rotating backgrounds has been studied in detail in
Refs.~\cite{Velandia2018,Velandia2020}) depends on how the dark matter (DM)
halo is modelled. It is therefore somewhat surprising that two distinct
strategies for embedding a Schwarzschild black hole in such an environment
coexist in the literature, and that they are not equivalent. Clarifying where
exactly they part ways and what this means for spinning-particle dynamics is
one of the purposes of this paper.

The first strategy,
introduced by Cardoso \emph{et al.}\ \cite{Cardoso2022} and applied to the
motion of spinning particles by Tan \emph{et al.}\ \cite{Tan2024}, begins from
a prescribed enclosed mass and solves the Einstein equations for an
anisotropic fluid. The same philosophy underlies the exact and analytic
solutions of Konoplya and Zhidenko \cite{KonoplyaZhidenko2022}, who treated a
broad range of profiles (Navarro--Frenk--White, Burkert, Hernquist, Moore \cite{Moore1999},
Taylor--Silk), and the study of generic dark matter profiles and their
gravitational-wave signatures by Figueiredo, Maselli and Cardoso
\cite{Figueiredo2023}. Very recently, a numerical density-first implementation
of this philosophy for Burkert, Einasto, and scalar-field-dark-matter profiles
has appeared \cite{Castillo2026}, demonstrating that the product
$g_{tt}g_{rr}$ deviates from $-1$ only at the level of the halo compactness
$\varepsilon_h\sim 8\pi\rho_0 r_0^2$, which agrees nicely with the
perturbative structure we shall establish analytically below. The spacetime is
\begin{equation}
  ds^2 = -f(r)\,dt^2 + \frac{dr^2}{1-2m(r)/r} + r^2d\Omega^2\,,
  \label{eq:metric_I}
\end{equation}
where $g_{rr}^{-1}\equiv g(r)=1-2m(r)/r$ and $f(r)$ satisfies the ODE
\begin{equation}
  \frac{rf'}{2f} = \frac{m(r)}{r-2m(r)}\,,\qquad f\to 1\text{ as }r\to\infty\,,
  \label{eq:f_ODE}
\end{equation}
with the Hernquist-based mass function \cite{Hernquist1990,Cardoso2022}
\begin{equation}
  m^{\rm Hq}(r) = \MBH + \frac{Mr^2}{(a_0+r)^2}
  \left(1-\frac{2\MBH}{r}\right)^2\,,
  \label{eq:m_hernquist}
\end{equation}
where $M$ is the total halo mass, $a_0$ its scale radius, and the factor
$(1-2\MBH/r)^2$ is the Schwarzschild suppression that pins the horizon at
$r=2\MBH$.
Because $f\neq g$, the metric is \emph{non-Birkhoff} ($g_{tt}g_{rr}\neq-1$),
and the spin--curvature coupling that drives the Mathisson--Papapetrou--Dixon
(MPD) dynamics retains its full structure. There is no standard name for it; we shall
call it the \emph{Cardoso--Hernquist} construction throughout.

The second strategy, introduced by Xu \emph{et al.}\ \cite{Xu2018} and since
widely adopted, instead derives the metric function from the Newtonian
rotation curve. Identifying the tangential velocity through
$v_{\rm tg}^2(r)\approx M_{\rm DM}(r)/r$ and integrating
$f_{\rm DM}(r)\approx\exp[2\!\int v_{\rm tg}^2/r\,dr]$, one then imposes the
Birkhoff condition $g_{rr}=f_{\rm DM}^{-1}$:
\begin{equation}
  ds^2 = -f_{\rm DM}(r)\,dt^2 + f_{\rm DM}(r)^{-1}dr^2 + r^2d\Omega^2\,.
  \label{eq:metric_II}
\end{equation}
We refer to this as the \emph{Birkhoff--rotation-curve} construction. It has
been applied to a wide range of halo profiles: the Einasto profile for M87 by
Liu, Yang, Xu and Long \cite{LiuYang2024}, the Beta, Burkert, Brownstein and
Moore models by Liu, Qiao and Tao \cite{Liu2024} and, very recently, the cored
Plummer profile by Senjaya and Sereewat \cite{Senjaya2026}. One detail of how
the black hole is added matters below. In Refs.~\cite{Xu2018,Liu2024} the two
pieces are combined \emph{additively}, $F(r)=f_{\rm DM}(r)-2\MBH/r$
(Ref.~\cite{Xu2018}, Eq.~17; Ref.~\cite{Liu2024}, Eq.~2.6), which moves the
horizon away from $r=2\MBH$ at first order in the halo mass. Throughout this
paper we compare instead against the \emph{horizon-pinned} Birkhoff form built
from the same $f_{\rm DM}$,
\begin{equation}
  f^{\rm II}(r)\equiv\Big(1-\frac{2\MBH}{r}\Big)f_{\rm DM}(r)\,,\qquad
  g^{\rm II}=f^{\rm II}\,,
  \label{eq:fII_def}
\end{equation}
which keeps the horizon at $2\MBH$ and, as Sec.~\ref{sec:classes} shows, has
the same $\mathcal{O}(k)$ kernel as the consistent embeddings. The two forms agree at
Newtonian order but not at the ISCO, where $1-2\MBH/r=2/3$; we return to the
additive form in Sec.~\ref{sec:classes}.

The geodesic side of this question has, in fact, been worked out at first order
rather recently. Deng, Liu and Guo \cite{Deng2026} obtained the general
response of the ISCO to a halo with radial stress; Fonseca \emph{et al.}
\cite{Fonseca2026} gave the exact marginal-stability condition for Einstein
clusters together with the low-compactness shifts; Toshmatov, Rahimov and
Stuchl\'ik \cite{Toshmatov2026} gave a closed-form Einstein cluster with a
Hernquist-type density and a sharp inner edge, inside which the spacetime is
Schwarzschild with a rescaled time; and G\'omez \cite{Gomez2026}
obtained the leading photon-sphere and shadow shifts for a generic profile. A
review by Bolokhov \cite{Bolokhov2026b} has meanwhile put the underlying point
in general terms: a galactic density law plus a Newtonian rotation curve does not
determine a relativistic spacetime, because the pressure components and the
near-horizon behaviour must also satisfy the Einstein equations. That the
background density alone does not close a problem has also been seen in the
perturbation sector, where different prescriptions for perturbing the same
Hernquist matter give different spectra \cite{Chakraborty2025,Pezzella2025}. We
take all of these as input. Linear-in-spin motion in static spherically symmetric
spacetimes has been studied in general \cite{Zalaquett2014,Witzany2024}, and
the motion of spinning particles has been studied numerically in several
backgrounds related to those we shall consider
\cite{Zhang2018,Mortazavimanesh2009,Larranaga2020,Jumaniyozov2025}. While this
manuscript was being completed, Sarkar \cite{Sarkar2026} obtained the
separatrix of eccentric orbits of a spinning particle in the
Cardoso--Hernquist spacetime, at the order to which we work here (linear in
the spin and in the halo compactness, mixed term included), together with
closed-form separatrix shifts for a general weak, static and spherically
symmetric deformation. The circular limit of those shifts is the pair of
formulas \eqref{eq:universal_general} and \eqref{eq:rsk_formula} on which
this paper rests. The two derivations are independent and agree identically
(Sec.~\ref{sec:cross_term}), and we do not claim the general formula as a
result of ours alone. Ref.~\cite{Sarkar2026} studies eccentric dynamics in
one embedding. What has not been asked, as far as we know, is which
observables can distinguish embeddings built from the same seed profile, and what
happens to them when the closure is varied. That is the question of this
paper. The mechanism behind the answer is simple. Deep inside a broad halo
the potential is nearly constant; in $g_{tt}$ such a constant only rescales
the clock and does not move the ISCO, but a metric of Birkhoff form, $g=f$,
carries the same constant into the radial geometry, where the gyroscope and
the spin--halo term of the ISCO detect it.

We have organised the paper around it, with the general statements first.
Section~\ref{sec:general} establishes the degeneracy of circular-geodesic
observables, derives the universal ISCO law and sorts the embeddings by the
$\mathcal{O}(k)$ kernel of $g_{tt}$, which is where the consistency criticism
of Ref.~\cite{Bolokhov2026} acquires a quantitative meaning; it ends with the
spike discriminant. Section~\ref{sec:gyro} shows that a gyroscope carried on a
circular geodesic already separates the embeddings at first order in the halo
mass. Sections~\ref{sec:hybrid}--\ref{sec:energy} construct the hybrid metric
for the Beta profile, which serves as the worked example throughout, and
examine its source. Section~\ref{sec:cross_term} turns to the ISCO of spinning
particles and gives the universal cross-term and its exact $\psi$-split, and
Sec.~\ref{sec:lambda_spin} lets the radial stress vary, ending with a smooth
source that satisfies the weak and null energy conditions.
Section~\ref{sec:beyond} notes that the same formulas apply to any static
deformation of Schwarzschild, with the catalogue of six backgrounds in
Appendix~\ref{app:beyond}. Appendix~\ref{app:mpd} collects conventions, and
Appendix~\ref{app:dephasing} estimates the phase scale of the conservative
effects; it is small, and we think it is better to say so at the start.

\subsection{The Consistency Criticism}

Bolokhov \cite{Bolokhov2026} showed that the Birkhoff--rotation-curve
procedure is not, in general, a consistent solution of the Einstein equations:
setting $g=f$ while using a Newtonian mass--velocity relation forces the
energy--momentum tensor to take the form
\begin{equation}
  P_r = -\rho\,,\qquad
  P_t = -\frac{r\rho'}{2} - \rho\,,
  \label{eq:bolokhov}
\end{equation}
where $\rho$ is not the intended halo profile but a different
function. For the horizon-pinned form \eqref{eq:fII_def} used below, this
effective source satisfies the weak, null and strong energy conditions at
first order in the halo mass (Sec.~\ref{sec:energy}); the objection is not a
violation but that the source is not the seed density.
The original construction \cite{Xu2018} does verify the energy conditions for
the effective source it generates; Bolokhov's point is that this source is not
the advertised density profile, so the spacetimes are best regarded as
parametric deformations of Schwarzschild rather than literal embeddings of the
named galactic halos.

The Cardoso--Hernquist metric is, by contrast, immune to this criticism in
its construction: it begins from the exact mass function
\eqref{eq:m_hernquist} and solves the field equation \eqref{eq:f_ODE}
exactly, producing a consistent anisotropic fluid. We verify in
Sec.~\ref{sec:energy} that the resulting source additionally satisfies the
weak and null energy conditions at the order to which we work.

\subsection{The Hybrid Strategy}
\label{sec:strategy}

Our attitude in this paper is that one should not have to choose between
consistency and realism. We therefore combine the strengths of both
approaches: we retain the non-Birkhoff structure of the Cardoso--Hernquist
construction, namely the ODE \eqref{eq:f_ODE} and the relation
$g(r)=1-2m(r)/r$, but replace the Hernquist mass \eqref{eq:m_hernquist} by a
DM mass function built from one of the empirical profiles used by Liu, Qiao
and Tao \cite{Liu2024}. The resulting spacetime solves \eqref{eq:f_ODE}
exactly, and is therefore a genuine solution of the Einstein equations sourced
by an anisotropic fluid; it has $g\neq f$ and hence $\psi\neq1$, so the full
MPD spin--curvature coupling survives intact; and it reduces to the
Cardoso--Hernquist case when the profile is Hernquist, which provides an
immediate consistency check on everything that follows.
We focus on the Beta profile as the analytic case study, because its mass
integral admits a closed form; the Burkert and Navarro--Frenk--White profiles
follow in the same way (Sec.~\ref{sec:universality}).

\section{What circular geodesics see, and what they do not}
\label{sec:general}

This section collects the statements that hold for any static, spherically
symmetric halo and any embedding at first order in the halo mass; the Beta
profile of Sec.~\ref{sec:hybrid} is used only as an illustration.
Throughout, the halo enters through a mass scale $k$ (a length in geometrized
units): the enclosed halo mass is $k\mu(r)$, with $\mu$ dimensionless, and we
work to first order in $k$. Where numbers are quoted for the Beta profile,
$\rho=\rho_0[1+(r/h)^2]^{-3/2}$ with core radius $h$, $k\equiv h^3\rho_0$ and
enclosed mass $M_{\rm DM}$ given in Sec.~\ref{sec:hybrid}.

\subsection{Effective potential of a spinning particle}
\label{sec:potential}

For a spinning particle with Tulczyjew supplementary condition, spin aligned
with the orbital angular momentum, and metric $ds^2=-f\,dt^2+g^{-1}dr^2+r^2d\Omega^2$,
the radial equation to linear order in the spin reads
$(p^r)^2/m^2 = A\ebar^2 + B\ebar + C$ with (Appendix~\ref{app:mpd})
\begin{align}
  A &= \frac{g}{f} = \frac{1}{\psi^2}\,,
  \label{eq:A_full}\\[4pt]
  B &= \frac{(2f-rf')}{r^2}\Big(\frac{g}{f}\Big)^{3/2}\sbar\,\jbar\,\MBH^2
     = \frac{2f-rf'}{r^2\psi^3}\,\sbar\,\jbar\,\MBH^2\,,
  \label{eq:B_full}\\[4pt]
  C &= -\,g\Big(1+\frac{\jbar^2\MBH^2}{r^2}\Big)
     = -\frac{f}{\psi^2}\Big(1+\frac{\jbar^2\MBH^2}{r^2}\Big)\,,
  \label{eq:C_full}
\end{align}
where $\psi\equiv\sqrt{f/g}$. Linear order in $\sbar$ is all that is required
for the $\mathcal{O}(\sbar k)$ analysis of Sec.~\ref{sec:cross_term}, since
$\mathcal{O}(\sbar^2)$ terms in the potential contribute to $\rISCO$ only at
$\mathcal{O}(\sbar^2)$. At $\sbar=0$, \eqref{eq:A_full}--\eqref{eq:C_full} give
$(p^r)^2/m^2 = g\,[\,\ebar^2/f - 1 - \jbar^2\MBH^2/r^2\,]$ for any $\psi$: the
$g_{rr}$ dependence is an overall factor, which is the origin of the degeneracy
shown in Sec.~\ref{sec:degeneracy}.

\subsection{Scheme-independent observables at $\mathcal{O}(k)$}
\label{sec:degeneracy}

Everything that follows rests on one elementary observation, which we shall
call the degeneracy of circular-geodesic observables: \emph{for
$ds^2=-f\,dt^2+g^{-1}dr^2+r^2d\Omega^2$ with arbitrary $f$ and $g$, the radius,
specific energy, specific angular momentum and orbital frequency of every
circular geodesic, and in particular of the ISCO, depend on $f$ alone.} The
argument is short. At $\sbar=0$ the radial equation is $(p^r)^2/m^2=g\,W$ with
$W=\ebar^2/f-1-\jbar^2\MBH^2/r^2$. Since $g>0$ outside the horizon, the circular
conditions $W=W'=0$ and the marginal condition $W''=0$ are independent of $g$; they
give $\ebar^2=2f^2/(2f-rf')$, $\jbar^2\MBH^2=r^3f'/(2f-rf')$,
$\Omega^2=f'/(2r)$, and the ISCO condition $3ff'-2rf'^2+rff''=0$.

Two constructions that agree on $g_{tt}$ to $\mathcal{O}(k)$ thus predict the
same $\rISCO$, $\eISCO$, $\jISCO$, $\Omega(r)$ and photon sphere to that order,
whatever their $g_{rr}$. This is the case for the hybrid and the
Birkhoff--rotation-curve metrics, Eq.~\eqref{eq:f_hybrid_beta} of
Sec.~\ref{sec:fmetric}: their ISCO
observables coincide identically, including the $\arcsinh(6\MBH/h)$ terms that
appear in the ISCO energy and angular momentum, which originate in $f$ (their
closed forms are elementary and we do not reproduce them). The same statement
appears in Ref.~\cite{Deng2026}, Sec.~III\,C, for the ISCO radius and the photon
sphere; we state it here for every circular-orbit quantity because everything
that follows rests on it. These observables are, in other words, scheme-blind
calibrators of the halo rather than discriminators between embeddings. It is
worth noting, however, that the degeneracy is not a property of consistent
embeddings in general; it holds within a class of embeddings which we
identify in Sec.~\ref{sec:classes}. It is also a statement about strictly circular orbits and the light
ring. For a slightly eccentric geodesic the radial epicyclic frequency is
$\kappa_r^2\propto V''=gW''$ at the circular orbit, so it carries the local
value $g(r_0)$ and does see $g_{rr}$ at $\mathcal{O}(k)$ for $r_0>6\MBH$;
periapsis precession is therefore a scheme-sensitive observable in its own
right \cite{Harada2023}, and we come back to it in Sec.~\ref{sec:conclusions}.
At the ISCO itself $\kappa_r$ vanishes, and the spin--orbit coupling is what
reinstates the dependence on $g_{rr}$ in the orbit there. The degeneracy
concerns the kinematics of the orbit only: a gyroscope carried along the
same circular geodesic sees $g_{rr}$ at every radius (Sec.~\ref{sec:gyro}).

\subsection{The universal ISCO law}
\label{sec:universality}

For $\sbar=0$ the effective potential reduces to the geodesic one and, by
the degeneracy of Sec.~\ref{sec:degeneracy}, the ISCO condition involves $f$ alone:
\begin{equation}
  3f\,f' - 2r\,(f')^2 + r\,f\,f'' = 0\,.
  \label{eq:ISCO_cond}
\end{equation}
One verifies that for $f=f_0=1-2\MBH/r$ this gives $r=6\MBH$ exactly. Writing
the perturbed metric function as $f=f_0(1+k\varphi)$ and linearising
\eqref{eq:ISCO_cond}, the function $\varphi$ itself
drops out of the shift because the unperturbed condition vanishes at
$r_0=6\MBH$; what survives is a fixed linear combination of the first two
derivatives,
\begin{equation}
  \delta r = -96\,k\,\MBH^2\left[\varphi'(6\MBH) + 3\MBH\,\varphi''(6\MBH)\right].
  \label{eq:universal_general}
\end{equation}
For an embedding with $k\varphi=2\Phi_N$ (the Newtonian kernel, class (N) of
Sec.~\ref{sec:classes}) and a halo whose Newtonian potential takes the form
$\Phi_N(r)=-(4\pi k/r)\,Q(r)$, as is the case for every profile considered
here, one has $\varphi=-(8\pi/r)Q$, and substituting into
\eqref{eq:universal_general} produces a second cancellation: the $Q(6\MBH)$
and $Q'(6\MBH)$ contributions from $\varphi'$ and $\varphi''$ eliminate each other through
the specific weights in \eqref{eq:universal_general}, leaving
\begin{equation}
  \delta r = 384\pi\,k\,\MBH^2\,Q''(6\MBH)\,.
  \label{eq:universal_Q}
\end{equation}
The entire DM-induced ISCO shift is controlled by the second derivative of the
halo potential generator at the Schwarzschild ISCO. Since differentiating an
enclosed-mass integral twice returns essentially the local density profile,
$Q''$ is algebraic whenever $\rho(r)$ is, regardless of any transcendental
functions appearing in $M_{\rm DM}(r)$ itself. This is why the transcendental
terms of the Beta enclosed mass cancel from the ISCO radius
(Sec.~\ref{sec:beta_isco}), and the cancellation recurs for any profile with
an algebraic density. The Burkert and Navarro--Frenk--White
profiles follow in the same way and are likewise algebraic in $h$ and $\MBH$;
for any cored profile the shift tends to $-2304\pi\rho_0\MBH^3$ when
$h\gg\MBH$, since only the central density is sampled across the strong-field
region. We have checked the Beta, Burkert and NFW cases to fifty digits and do
not reproduce them here: as Sec.~\ref{sec:classes} shows, they follow in one line
from the class-(N) response.

The universal formula \eqref{eq:universal_Q} admits a reformulation that makes
its physical content transparent. Since $Q$ is defined through the Newtonian
potential, $\Phi_N=-(4\pi k/r)Q$, the Poisson equation
$\nabla^2\Phi_N=4\pi\rho$ gives $(r\Phi_N)''=4\pi\rho\,r$, i.e.\
$Q''(r)=-r\,\rho(r)/k$ identically. Evaluating at $r_0=6\MBH$,
\begin{equation}
  \Delta r_{\rm ISCO} = -\,2304\pi\,\MBH^3\,\rho(6\MBH)
  \label{eq:local_identity}
\end{equation}
in geometrized units: \emph{the leading ISCO shift measures the density of the seed dark
matter profile at the ISCO itself}, for any spherical profile embedded in
class (N) of Sec.~\ref{sec:classes} (the hybrid and rotation-curve
constructions). For a class-(R) embedding the enclosed mass does not cancel and
the law is \eqref{eq:class_shifts} at $\lambda=0$. The Beta, Burkert and NFW
closed forms, and the cored plateau, are special cases of
\eqref{eq:local_identity}; any further profile costs one evaluation.

\subsection{Embedding classes and the radial-stress closure}
\label{sec:classes}

Let us write $g=1-2m(r)/r$ with $m=\MBH+k\mu(r)$ and allow the halo to carry a
radial pressure $P_r$. The $tt$ and $rr$ Einstein equations then give the
Tolman--Oppenheimer--Volkoff relation, and its $\mathcal{O}(k)$ content, with
$f=f_0(1+k\varphi)$, is the kernel
\begin{equation}
  \varphi'(r)=\frac{2\mu(r)}{(r-2\MBH)^2}+\frac{8\pi r^2\,P_r(r)/k}{r-2\MBH}\,.
  \label{eq:kernel}
\end{equation}
Since every $f$-only observable is a functional of $\varphi$
(Sec.~\ref{sec:degeneracy}), two embeddings are degenerate at
$\mathcal{O}(k)$ if and only if they share \eqref{eq:kernel} and the clock
normalisation, i.e.\ the constant in $\varphi$, which asymptotic flatness fixes
in terms of the halo beyond the orbit (an outer cutoff changes it). The ISCO
radius depends only on $\varphi'$ and $\varphi''$ and is insensitive to that
constant; the ISCO energy and frequency referred to infinity are not. One sees at once
that the density profile alone does not fix the kernel; the closure does, which
is the point made in general terms by Bolokhov \cite{Bolokhov2026,Bolokhov2026b}. A parametrisation of halo geometries by the enclosed mass function itself, with the Einstein-cluster closure, has been proposed by Ghosh \emph{et al.}\ \cite{Ghosh2026}. A direct illustration is the comparison by Fauzi, Ramadhan and Sulaksono \cite{Fauzi2026} of the two closures $P_r=-\rho$ and $P_r=0$ for one and the same mass function: already the photon sphere moves in opposite directions in the two cases.
Adopting the constant closure $P_r=\lambda\rho$ of Deng, Liu and Guo
\cite{Deng2026}, and inserting \eqref{eq:kernel} into the universal law
\eqref{eq:universal_general}, the leading ISCO shift comes out linear in
$\lambda$,
\begin{equation}
\begin{split}
  \Delta r_{\rm ISCO}&=k\big(C_\rho+\lambda C_p\big)\,,\\
  C_\rho&=\big[6\mu-36\MBH\mu'\big]_{6\MBH},\qquad
  C_p=-\big[12\MBH\mu'+144\MBH^2\mu''\big]_{6\MBH},
\end{split}
  \label{eq:class_shifts}
\end{equation}
where $k\mu$ is the enclosed halo mass, so that $\mu$ is dimensionless and $k$ carries the dimension of length. Equation~\eqref{eq:class_shifts} is nothing but the
Schwarzschild case of the first-order response criterion of Ref.~\cite{Deng2026},
which we thus recover as a consequence of \eqref{eq:universal_general}; we have
checked that the two agree identically for arbitrary $\mu$. Three cases are
worth distinguishing.
\begin{enumerate}
\item[(N)] \emph{Newtonian kernel}, $\varphi'=2\hat\mu/r^2$, giving
  $\Delta r=-2304\pi\MBH^3\rho(6\MBH)$ with $\rho=k\hat\rho$ the density of the seed profile. (The physical density of the
  suppressed source is $(f_0^2\,k\hat\mu)'/(4\pi r^2)$, not $\rho$; the degeneracy
  below holds at fixed seed profile.) The hybrid metric of this work
  realises it with $\lambda=0$ and the suppressed mass function
  $\mu=\hat\mu(1-2\MBH/r)^2$, which is the device of Cardoso \emph{et al.}
  \cite{Cardoso2022} applied to the Beta profile; related depleted Einstein
  clusters, with a $(1-4\MBH/r)^n$ factor on the density instead, were
  constructed by Shen \emph{et al.} \cite{Shen2024}, and Konoplya and Zhidenko
  \cite{KonoplyaZhidenko2022} suppress the density at the horizon by
  $(1-2\MBH/r)^{n+1}$ for a generic three-parameter family that contains the
  Beta profile as a member. Suppressing the density rather than the mass does
  not land exactly on the Newtonian kernel: for a cored profile with the latter factor at $n=0$,
  \eqref{eq:class_shifts} at $\lambda=0$ gives $-2560\pi\rho_0\MBH^3$ instead of
  $-2304\pi\rho_0\MBH^3$. The quadratic suppression of the mass, by contrast, cancels the
  relativistic denominator in \eqref{eq:kernel} exactly, so that the agreement
  \eqref{eq:f_hybrid_beta} with the rotation-curve construction is a consequence
  of the suppression power rather than a coincidence. The rotation-curve metric
  realises the same kernel by fixing $f$ from $v_{\rm tg}^2=rf'/(2f)$; its induced source
  then carries $\lambda=-1$, as we verify below.
\item[(R)] \emph{Bare Einstein cluster}, $\lambda=0$ with no suppression, giving
  $\Delta r=6k\mu(6\MBH)-5184\pi\MBH^3\rho(6\MBH)$; with the bare seed mass, this is a
  factor $3/2$ larger than (N) for a broad halo with a constant-density core at
  $6\MBH$, and $9(p-1)/(4p)$ times (N) for an inner power law $\mu\propto r^p$,
  i.e.\ $9/8$ for $p=2$. Equation~\eqref{eq:class_shifts} at $\lambda=0$ holds for any
  mass function, and for the Hernquist profile with the linear
  depletion $(1-r_{\rm in}/r)$ of Fonseca \emph{et al.} \cite{Fonseca2026} it
  gives $-6(36-r_{\rm in}^2/\MBH^2)\,M_H\MBH^2/a_0^2$ at leading order in
  $\MBH/a_0$: $-192\,M_H\MBH^2/a_0^2$ for $r_{\rm in}=2\MBH$, which is their
  low-compactness result and coincides with the class-(N) value of the
  Cardoso--Hernquist mass function \eqref{eq:m_hernquist}, and
  $-120\,M_H\MBH^2/a_0^2$ for $r_{\rm in}=4\MBH$, the first row of
  Table~\ref{tab:lambda}. For a sharp inner edge at $r_{\rm in}\ge6\MBH$, as in
  the exact cluster of Ref.~\cite{Toshmatov2026}, $\mu$ and $\rho$ vanish at the
  ISCO and the geodesic shift is zero: the ISCO acquires only the constant
  redshift of the interior, which changes $\eISCO$ and $\Omega$ referred to
  infinity but not $\rISCO$. If $r_{\rm in}>6\MBH$ and the spin is small
  enough for the orbit to remain in the vacuum interior, the spin--halo term
  \eqref{eq:rsk_formula} and the halo correction \eqref{eq:gyro_meff} to the
  gyroscope precession vanish as well, an exact check of both formulas. At
  $r_{\rm in}=6\MBH$ exactly the spinless result persists, but the
  derivatives of $\mu$ are discontinuous across the edge and the mixed
  spin--halo term requires a one-sided treatment, which we do not pursue.
\item[(P)] $\lambda\neq0$, the generic anisotropic closure.
\end{enumerate}

The rotation-curve construction deserves a closer look, since it is the one most
often used. Its $f$ is Newtonian by construction, since it is taken from the rotation curve, but its mass function carries no
suppression, and \eqref{eq:kernel} then forces a nonvanishing radial pressure.
Indeed, solving \eqref{eq:kernel} for $P_r$ with $g=f$ returns $P_r=-\rho$, i.e.\
$\lambda=-1$. That $g_{tt}g_{rr}=-1$ is equivalent to $\rho=-P_r$ is Jacobson's
theorem \cite{Jacobson2007}, and it is the relation \eqref{eq:bolokhov} on which
Bolokhov's criticism rests \cite{Bolokhov2026}; we have checked it numerically to
thirty digits for the Beta profile. Two things should be kept apart here. One can
also take $P_r=-\rho$ as a deliberate closure and solve the Einstein equations
with the \emph{physical} density, as Konoplya and Zhidenko have recently done
\cite{KonoplyaZhidenko2026}; in our language that is $\lambda=-1$ with the real
$\mu$, a member of class (P) rather than (N), and it is not degenerate with the
hybrid (these are the Models~1 and~2 of Ref.~\cite{Deng2026}, with their outward
ISCO shift). The rotation-curve metric is a different object: it fixes $f$ first
and only \emph{induces} $P_r=-\rho$ for a density that is not the seed one. What
follows from the kernel is therefore narrower than it may first appear.
The additive form $f_{\rm DM}-2\MBH/r$ of Refs.~\cite{Xu2018,Liu2024} is yet
another object. Writing it as $f_0(1+k\varphi_{\rm add})$ gives
$\varphi_{\rm add}=\varphi/f_0$, so its kernel is not Newtonian and the
enclosed mass does not cancel: for a halo with $\Phi_N=-(4\pi k/r)Q$ the
geodesic ISCO shift is $24\pi k[Q-4\MBH Q'+24\MBH^2Q'']_{6\MBH}$ instead of
\eqref{eq:local_identity}. For the Beta profile this is $+27.9$, $+10.2$ and
$+4.74$ (in units of $k$) at $h/\MBH=3,10,30$, against $-24.0$, $-4.56$ and
$-0.253$ for the class-(N) metrics: opposite in sign, long-range, and tending
to $48\pi k\MBH/h$ rather than to the local density. Its horizon sits at
$2\MBH+8\pi k\arcsinh(2\MBH/h)$. A moving horizon is by itself no objection
(the Reissner--Nordstr\"om and Kazakov--Solodukhin rows of
Table~\ref{tab:beyond} also move it while remaining smooth perturbations near
$6\MBH$); the point is that its kernel is not Newtonian, so that it is not
degenerate with the hybrid metric even at the geodesic level. This is why we compare the
hybrid metric against the horizon-pinned form \eqref{eq:fII_def} and not
against the additive one. (For completeness, its spin cross-term is also
long-range, $a_{11}^{\rm add}=17.3,\,6.71,\,0.997$ at $h/\MBH=3,10,30$ for
the Beta profile, with the same leading term $8\sqrt6\pi/(3h)$ as the
horizon-pinned form; the two Birkhoff variants differ only at
relative order $\MBH^2/h^2$ in this sector.) The hybrid
($P_r=0$, suppressed mass) and the rotation-curve metric ($P_r=-\rho$,
unsuppressed) reach the same kernel by two routes and are degenerate in every
$f$-only observable \emph{at fixed seed profile} (and common clock
normalisation), not at fixed physical source:
they carry different $\rho$ and different $\lambda$, arranged so that $\varphi$
coincides. The consistency criticism and the ISCO degeneracy are, in this sense,
two readings of one kernel identity.

\subsection{Relativistic spikes and the capture boundary}
\label{sec:spikes}
\label{sec:spike}

The class dependence of the local law has a sharp consequence for dark matter
\emph{spikes} \cite{GondoloSilk1999}. In the Gondolo--Silk treatment the
captured particles are removed inside $r=4R_S=8\MBH$, through a numerically
fitted capture factor $g_\gamma(r)\simeq(1-4R_S/r)^3$, so that $\rho_{\rm GS}=0$
for $r<8\MBH$ (Ref.~\cite{GondoloSilk1999}, Eqs.~6 and 9); the relativistic
analysis of Sadeghian, Ferrer and Will \cite{SFW2013} moves the boundary
inwards to $r=2R_S=4\MBH$, and their numerical profiles are commonly
parametrised by the same cubic form with the new radius \cite{Mota2023},
$\rho_{\rm SFW}=\rho_R(1-4\MBH/r)^3(R_{\rm SP}/r)^{\gamma_{\rm sp}}$. Since the
spike mass function vanishes inside its own capture boundary, no suppression
device is needed to pin the horizon; but by Sec.~\ref{sec:classes} this places the
spike in class (R), and the law that applies is
\eqref{eq:class_shifts} at $\lambda=0$, with the enclosed spike mass
$k\mu(6\MBH)=\int_{4\MBH}^{6\MBH}4\pi r^2\rho\,dr$. Now, the ISCO sits between the
two capture boundaries, and so
\begin{equation}
\begin{split}
  \Delta r_{\rm ISCO}^{\rm GS}&=0\,,\qquad
  \Delta r_{\rm ISCO}^{\rm SFW}
  =\mathcal{C}(\gamma_{\rm sp})\,\pi\MBH^3\rho_R
   \Big(\frac{R_{\rm SP}}{6\MBH}\Big)^{\gamma_{\rm sp}}\,,\\
  \mathcal{C}(7/3)&=\tfrac{239136}{7}-\tfrac{104976}{7}\,2^{2/3}3^{1/3}\simeq-171.3\,,
\end{split}
  \label{eq:spike_shift}
\end{equation}
where $\mathcal{C}(\gamma_{\rm sp})$ is elementary for any slope, the integrand
being a polynomial in $r$ times $r^{-\gamma_{\rm sp}}$. A Gondolo--Silk spike
therefore leaves the ISCO radius unmoved at $\mathcal{O}(k)$, while an SFW spike does not.
Had the spike been embedded in class (N) the coefficient would have been
$\mathcal{C}_N=-256/3\simeq-85.3$ in the same convention; the factor of about two between the two is the class
separation of Sec.~\ref{sec:classes} for this steep profile.

As for the magnitude, with M87$^*$ parameters ($\MBH=6.5\times10^{9}M_\odot$, $R_{\rm SP}\simeq0.32$\,kpc,
$\rho_R\simeq0.30\,\MBH\,{\rm kpc}^{-3}$, $\gamma_{\rm sp}=7/3$
\cite{Mota2023}) the density at the ISCO is
$\rho(6\MBH)\simeq1.2\times10^{11}M_\odot\,{\rm pc}^{-3}$ and
$|\Delta r|/\MBH\simeq8\times10^{-6}$, many orders of magnitude above the
smooth-halo value. One should keep in mind, however, that this is a conservative,
$f$-only effect, and that its observational reach is limited. For M87$^*$ the
orbital-frequency shift is $\delta\Omega/\Omega\sim10^{-5}$, but the source lies
far below the LISA band; for the lighter benchmarks of
Appendix~\ref{app:dephasing}, $\delta\Omega/\Omega\sim10^{-9}$--$10^{-7}$, and the
conservative phase accumulated over a quadrupole inspiral from $20\MBH$ is of
order $10^{-3}$--$10^{-2}$\,rad (below $10^{-3}$\,rad over the final four years
for the $10^6M_\odot$ case), several orders below the dissipative dephasing of
the same spike. A fixed-radius frequency residual sets a phase scale, not a
detection threshold, and we draw no detectability conclusion from it (independent handles on the spike density, such as reverberation mapping \cite{RM2025}, are a separate matter). The value of \eqref{eq:spike_shift} is rather
structural: it is a clean, scheme-independent marker of the capture boundary and
of the embedding class. Two properties of the class-(R) SFW source follow at once.
Because $\rho_{\rm SFW}\propto(1-4\MBH/r)^3$ vanishes cubically at the capture
radius, the mass function vanishes to fourth order and the metric joins the
interior Schwarzschild region without a surface layer; and since the source is
supported at $r\ge4\MBH>\tfrac52\MBH$, the inner-radius bound of
Sec.~\ref{sec:energy} implies that it satisfies the weak, null, strong and
dominant conditions everywhere outside the horizon, which the horizon-suppressed
hybrid does not. Self-consistent Einstein-cluster spikes with the $4\MBH$
boundary have been constructed by Maeda, Cardoso and Wang \cite{Maeda2025};
Eq.~\eqref{eq:spike_shift} is the closed-form $\mathcal{O}(k)$ ISCO response of
that class of source. The dissipative sector we leave aside; the rotating spike
metric of \cite{Yue2024} would be a natural background for it.

\section{Gyroscope precession: the embedding at first order in the halo mass}
\label{sec:gyro}

Before turning to the orbit of a spinning particle, consider its spin alone.
At zeroth order in $\sbar$ the particle follows a geodesic and its spin vector
is parallel-transported. On a circular geodesic of radius $r$ in
$ds^2=-f\,dt^2+g^{-1}dr^2+r^2d\Omega^2$ the transport equations have constant
coefficients, and the in-plane components of the spin rotate with respect to
the radial direction at a proper-time rate $\omega$ given by
\begin{equation}
  \mathcal{R}(r)\equiv\frac{\omega}{\dot\phi}
  =\sqrt{\frac{g}{f}\Big(f-\frac{rf'}{2}\Big)}\,,
  \label{eq:gyro_R}
\end{equation}
so that the geodetic precession accumulated per orbit is
$2\pi(1-\mathcal{R})$. For Schwarzschild $\mathcal{R}=\sqrt{1-3\MBH/r}$, and for
Schwarzschild--de~Sitter the cosmological constant drops out of
\eqref{eq:gyro_R} identically. That this rate involves $g_{rr}$ at first order
is textbook material: for $f=1-2\MBH/r$ and $g=1-2\gamma_{\rm PPN}\MBH/r$ one
recovers the weak-field rate $(\gamma_{\rm PPN}+\tfrac12)\MBH/r$ per radian
\cite{Will2014}. The prefactor $\sqrt{g/f}=1/\psi$ is the factor
$1/\sqrt{-g_{tt}g_{rr}}$ of Ref.~\cite{Sarkar2026}, Eq.~(27), and spin
precession in general spherically symmetric spacetimes has been studied in
Ref.~\cite{Pang2025}. We make no claim on \eqref{eq:gyro_R} itself. What
concerns us is what it says about embeddings.

Linearising with $f=f_0(1+k\varphi)$ and $g=f_0(1+k\gamma)$,
\begin{equation}
  \delta\ln\mathcal{R}=k\Big[\frac{\gamma(r)}{2}
  -\frac{r(r-2\MBH)}{4(r-3\MBH)}\,\varphi'(r)\Big]\,,
  \label{eq:gyro_lin}
\end{equation}
so that $g_{rr}$ enters undifferentiated, at first order in the halo mass, and
at every radius; no spin--orbit coupling is needed. The degeneracy of
Sec.~\ref{sec:degeneracy} is not contradicted, since it concerns the orbit and not what is carried along
it. Inserting the kernel \eqref{eq:kernel} and $k\gamma=-2k\mu/(r-2\MBH)$,
\begin{equation}
  \delta\ln\mathcal{R}
  =-\frac{3\big[k\mu(r)+\tfrac{4\pi}{3}r^3P_r(r)\big]}{2(r-3\MBH)}
  =\delta\ln\sqrt{1-\frac{3m_{\rm eff}(r)}{r}}\,,\qquad
  m_{\rm eff}=\MBH+k\mu+\frac{4\pi}{3}r^3P_r\,.
  \label{eq:gyro_meff}
\end{equation}
For vanishing radial stress (the Cardoso--Hernquist metric, the hybrid, the
Einstein cluster) the gyroscope therefore precesses at the Schwarzschild rate
with $\MBH$ replaced by the mass enclosed by its orbit. This statement is in
fact exact: \eqref{eq:gyro_R} and the radial Einstein equation,
$rf'/2f=(m+4\pi r^3P_r)/(r-2m)$ with $g=1-2m/r$, give
$\mathcal{R}^2=1-3m(r)/r-4\pi r^2P_r(r)$ wherever a circular timelike geodesic
exists, with no expansion in the halo mass; only the matching of the lapses of
two constructions is perturbative. The effect is local:
for a broad core it is $\propto\rho_0r^3$, and for the hybrid Beta metric at
the ISCO $\delta\ln\mathcal{R}\to-64\pi k\MBH^2/h^3$. A radial stress adds to
the enclosed mass with the weight $4\pi r^3/3$; for $P_r=-\rho$ with uniform
density the two cancel, which is the de~Sitter statement above.

In a metric of Birkhoff form $\gamma=\varphi$, and \eqref{eq:gyro_lin} is
dominated by $k\varphi/2$, that is, by the halo potential at the orbit, which
is set by the halo as a whole. For the horizon-pinned rotation-curve metric
\eqref{eq:fII_def} with the Beta profile (Sec.~\ref{sec:hybrid}), $\delta\ln\mathcal{R}\to-4\pi k/h$
when $h\gg r$, a quantity of the order of the halo compactness and independent
of $r$. The origin is geometric. Deep inside the halo $f^{\rm II}=g^{\rm II}\simeq(1+c)f_0$
with $c=k\varphi$ constant, which after a redefinition of the mass is the
global-monopole form of Appendix~\ref{app:beyond}: the Birkhoff construction places a solid-angle deficit
at the black hole, and a consistent embedding does not. The ordering in
Table~\ref{tab:gyro} is general. Let $U=k\hat\mu$ be the seed enclosed mass and
$\Phi_N'=U/r^2$, $\Phi_N(\infty)=0$; the hybrid metric has
$\delta m_{\rm hyb}=f_0^2U$ and the horizon-pinned metric
$\delta m_{\rm pin}=-(r-2\MBH)\Phi_N$ [Eq.~\eqref{eq:pinned_ec}]. At matched
$f$, $\mathcal{R}\propto\sqrt g$, and one has
$\delta m_{\rm pin}-\delta m_{\rm hyb}\ge f_0(1-f_0)U\ge0$ for any seed with
$U,U'\ge0$ (since $-\Phi_N\ge U/r$), so the horizon-pinned metric precesses
more than the hybrid at every radius.
Table~\ref{tab:gyro} compares the two.

\begin{table}[h!]
\centering
\renewcommand{\arraystretch}{1.2}
\begin{tabular}{cccc}
\toprule
$r/\MBH$ & $h/\MBH$ & hybrid, class (N) & horizon-pinned rotation-curve \\
\midrule
$6$ & $3$ & $-1.534$ & $-3.790$ \\
$6$ & $10$ & $-0.1517$ & $-1.267$ \\
$6$ & $30$ & $-7.19\times10^{-3}$ & $-0.4197$ \\
$6$ & $100$ & $-2.00\times10^{-4}$ & $-0.1257$ \\
$10$ & $3$ & $-1.656$ & $-3.101$ \\
$10$ & $10$ & $-0.3003$ & $-1.233$ \\
$10$ & $30$ & $-1.93\times10^{-2}$ & $-0.4195$ \\
$10$ & $100$ & $-5.69\times10^{-4}$ & $-0.1257$ \\
\bottomrule
\end{tabular}
\caption{$\delta\ln\mathcal{R}$ per unit $k/\MBH$ for the Beta profile
(units $\MBH=1$), from Eq.~\eqref{eq:gyro_lin}. The hybrid column falls as
$h^{-3}$, following the enclosed mass; the rotation-curve column tends to
$-4\pi/h$.}
\label{tab:gyro}
\end{table}

This is the same contrast, local against long-range, that we shall find in
the spin--halo term of the ISCO (Sec.~\ref{sec:cross_term}), one order lower in
the spin and without restriction to the ISCO. As for observability, in an
inspiral the precession frequency enters the signal through the component of
the secondary spin orthogonal to the orbital angular momentum, and in a
consistent embedding the effect is as small as the other local ones
(Appendix~\ref{app:dephasing}). Its use here is structural: it identifies the
long-range term of the Birkhoff form as a property of that construction and not
of the halo.

\section{The Beta Profile and Hybrid Mass Function}
\label{sec:hybrid}

\subsection{Profile and Mass Integral}

The Beta density profile \cite{CavaliereFusco1976} is
\begin{equation}
  \rho_{\rm Beta}(r) = \frac{\rho_0}{(1+(r/h)^2)^{3/2}}\,,
  \label{eq:rho_beta}
\end{equation}
where $\rho_0$ is the central density and $h$ is the characteristic radius.
We define $k\equiv h^3\rho_0$ as the DM mass scale.
The enclosed DM mass integrates exactly:
\begin{equation}
  M_{\rm DM}^{\rm Beta}(r)
  = 4\pi k\left[\arcsinh\!\left(\frac{r}{h}\right)
    - \frac{r/h}{\sqrt{1+(r/h)^2}}\right].
  \label{eq:M_DM_Beta}
\end{equation}
Differentiating recovers $dM_{\rm DM}^{\rm Beta}/dr = 4\pi r^2\rho_{\rm Beta}$, as it should.

\subsection{Hybrid Mass Function}

To build the metric we cannot use the bare halo mass \eqref{eq:M_DM_Beta}
directly, because adding it to the black hole mass would shift the event
horizon away from $r=2\MBH$ and, in the strong-field region, could even
overwhelm the black hole contribution. Following the Cardoso--Hernquist
prescription, we therefore multiply the DM mass by the Schwarzschild
suppression factor $(1-2\MBH/r)^2$, which vanishes quadratically at the horizon
and tends to unity far away:
\begin{equation}
  m_{\rm hyb}^{\rm Beta}(r) = \MBH
    + M_{\rm DM}^{\rm Beta}(r)\left(1-\frac{2\MBH}{r}\right)^2\,.
  \label{eq:m_hyb_beta}
\end{equation}
This guarantees the two limiting behaviours
$m_{\rm hyb}\to\MBH$ as $r\to 2\MBH$ (the horizon stays at the Schwarzschild
radius) and $m_{\rm hyb}\to\MBH+M_{\rm DM}^{\rm Beta}(r)$ as $r\to\infty$, i.e.\ the
suppression factor becomes irrelevant far from the hole. For profiles with $\rho\sim r^{-3}$ at large $r$ (Beta, Burkert,
NFW) the enclosed mass grows logarithmically, so a finite ADM mass
$\MBH+M_{\rm DM}(r_{\rm cut})$ requires an outer truncation; since
$m_{\rm hyb}/r\to0$ regardless, the metric is asymptotically flat and the
local quantities around $6\MBH$, such as $\rISCO$, do not depend on the cutoff.
The cutoff does change $f$ in the interior by a constant factor, i.e.\ the
clock normalisation, and hence the ISCO energy and orbital frequency referred
to infinity, at fixed ISCO radius. The
metric function $g(r)=1-2m_{\rm hyb}/r$ is then explicit. We note that this
suppression factor is a modelling device chosen to fix the horizon; its
physical acceptability (in particular, whether the resulting fluid satisfies
the energy conditions) is not automatic and is established separately in
Sec.~\ref{sec:energy}.

\section{The Metric Function $f(r)$ at $\mathcal{O}(k)$}

\subsection{Perturbative Solution of the ODE}
\label{sec:fmetric}

We solve the field equation \eqref{eq:f_ODE} perturbatively in $k$ rather than
exactly. A word on what is small. In a real galaxy the halo mass $\sim4\pi k$
exceeds the black hole mass by many orders of magnitude, so $k/\MBH$ is not a
small number; what is small is the dimensionless metric perturbation at the
radii of interest, which for $r\ll h$ is the halo compactness
$8\pi k/h=8\pi\rho_0h^2\sim v_{\rm tg}^2\sim10^{-7}$--$10^{-6}$, while for
$h\sim\MBH$ it is $k/\MBH$ itself. The expansion in $k$ below is an expansion
in that quantity, and every $\mathcal{O}(k)$ shift at $6\MBH$ comes out
multiplied by the appropriate power of $\MBH/h$. We expand the metric function as
$f=f_0+k f_1+\mathcal{O}(k^2)$, where $f_0=1-2\MBH/r$ is the Schwarzschild
solution recovered when the halo is absent.
Substituting the hybrid mass function \eqref{eq:m_hyb_beta} into
\eqref{eq:f_ODE} and expanding to first order in $k$, the logarithmic
derivative of $f$ separates into a Schwarzschild part and an
$\mathcal{O}(k)$ correction:
\begin{equation}
\begin{split}
  \frac{d\ln f}{dr}
  &= \underbrace{\frac{2\MBH}{r(r-2\MBH)}}_{\text{Schwarzschild}}
  + k\,\mathcal{K}_1(r) + \mathcal{O}(k^2)\,,\\
  \mathcal{K}_1(r)&\equiv\frac{2M_{\rm DM}^{\rm Beta}(r)}{k\,r^2}
  =\frac{8\pi}{r}\left(\frac{\arcsinh(r/h)}{r} - \frac{1}{\sqrt{h^2+r^2}}\right)\,.
\end{split}
  \label{eq:ODE_expanded}
\end{equation}
The Schwarzschild piece integrates to $f_0=1-2\MBH/r$.
The $\mathcal{O}(k)$ correction is:
\begin{equation}
  \frac{d\ln(f/f_0)}{dr}\bigg|_{\mathcal{O}(k)}
  = -\frac{8\pi k(r - \sqrt{h^2+r^2}\,\arcsinh(r/h))}{r^2\sqrt{h^2+r^2}}\,.
  \label{eq:Upsilon_deriv}
\end{equation}
This integrates \emph{exactly} in closed form:
\begin{equation}
  \int \frac{d\ln(f/f_0)}{dr}\,dr
  = -\frac{8\pi k}{r}\arcsinh\!\left(\frac{r}{h}\right) + C\,.
  \label{eq:Upsilon_integral}
\end{equation}
Applying asymptotic flatness ($f\to 1$ as $r\to\infty$, i.e.\ $C=0$), we obtain
the central result of this section:

\begin{equation}
  f_{\rm hyb}^{\rm Beta}(r) = \left(1-\frac{2\MBH}{r}\right)
    \exp\!\left(-\frac{8\pi k}{r}\arcsinh\frac{r}{h}\right)
    + \mathcal{O}(k^2)\,.
  \label{eq:f_hybrid_beta}
\end{equation}
The exponential factor encodes the gravitational redshift induced by the dark
matter halo: it multiplies the Schwarzschild potential by a factor less than
unity, deepening the potential well, and reduces smoothly to $1$ both far from
the halo ($r\gg h$, where the halo potential $(8\pi k/r)\arcsinh(r/h)$ tends to zero even though the enclosed mass keeps growing logarithmically) and in the absence of
dark matter ($k\to0$).

\subsection{Relation to the Birkhoff--Rotation-Curve Metric}

Equation~\eqref{eq:f_hybrid_beta} is identical to the horizon-pinned Birkhoff
function $f^{\rm II}_{\rm Beta}(r)$ of Eq.~\eqref{eq:fII_def} built from the
rotation-curve function $f_{\rm DM}=\exp[-(8\pi k/r)\arcsinh(r/h)]$ of Liu,
Qiao and Tao \cite{Liu2024}. This is non-trivial: it means that to
$\mathcal{O}(k)$ the time--time metric component of the consistent embedding
is the same as that of the Birkhoff form with the same horizon. (It is not the
same as the additive function $f_{\rm DM}-2\MBH/r$ actually printed in
Ref.~\cite{Liu2024}; see Sec.~\ref{sec:classes}.)
The two schemes differ \emph{only} in $g_{rr}$:
\begin{align}
  g_{rr}^{\rm hyb} &= \left(1-\frac{2m_{\rm hyb}(r)}{r}\right)^{-1}\,,
  \label{eq:grr_hybrid}\\[4pt]
  g_{rr}^{\rm II} &= \left[f_{\rm Beta}^{\rm II}(r)\right]^{-1}
  = \left(1-\frac{2\MBH}{r}\right)^{-1}
    \exp\!\left(+\frac{8\pi k}{r}\arcsinh\frac{r}{h}\right)\,.
  \label{eq:grr_II}
\end{align}
Expanding both to $\mathcal{O}(k)$,
$g_{rr}^{\rm hyb}=f_0^{-1}+2M_{\rm DM}^{\rm Beta}/r$ and
$g_{rr}^{\rm II}=f_0^{-1}[1+(8\pi k/r)\arcsinh(r/h)]$, so that
\begin{equation}
  g_{rr}^{\rm hyb}-g_{rr}^{\rm II}
  =\frac{8\pi k}{r(r-2\MBH)\sqrt{h^2+r^2}}
   \Big[(2\MBH-r)\,r-2\MBH\sqrt{h^2+r^2}\,\arcsinh\frac rh\Big]
   + \mathcal{O}(k^2)\,.
  \label{eq:grr_diff}
\end{equation}
This difference drives $\psi\neq 1$ in the hybrid case.

\subsection{Geodesic ISCO for the Beta Profile}
\label{sec:beta_isco}

Inserting the hybrid Beta metric function \eqref{eq:f_hybrid_beta} in the
universal law \eqref{eq:universal_general}, or expanding \eqref{eq:ISCO_cond}
directly to $\mathcal{O}(k)$, gives
\begin{equation}
  r_{\rm ISCO}^{\rm Beta} = 6\MBH
    - \frac{2304\pi\MBH^3\,k}{(36\MBH^2 + h^2)^{3/2}}
    + \mathcal{O}(k^2,\sbar)\,.
  \label{eq:rISCO_beta}
\end{equation}
The $\arcsinh(6\MBH/h)$ that appears throughout $f$ has cancelled, as
\eqref{eq:universal_Q} and \eqref{eq:local_identity} require: the shift is
$-2304\pi\MBH^3\rho_{\rm Beta}(6\MBH)$.

We should say what is, and what is not, new here, since the agreement
\eqref{eq:f_hybrid_beta} bears on how the results below should be read.
Because the geodesic ISCO radius depends on
the spacetime only through $f$, the leading $\mathcal{O}(k)$ shift of the
\emph{radius} \eqref{eq:rISCO_beta} coincides with what the Birkhoff--rotation-curve metric
would give; it is not, at this order, a new number. What is new lives
elsewhere. First, there is the degeneracy statement
(Sec.~\ref{sec:degeneracy}, stated for the ISCO radius and the photon sphere
also in Ref.~\cite{Deng2026}) which says that \emph{all} circular-geodesic
observables (radius, energy, angular momentum, frequency) are $f$-only and
hence shared by the two schemes at $\sbar=0$, and with it a classification of
embeddings by their $\mathcal{O}(k)$ kernel (Sec.~\ref{sec:classes}). Second,
there is the $\psi$-channel of the spin--halo cross-term, \eqref{eq:psi_split},
which is identically absent in any Birkhoff treatment and which, as we shall see,
cancels the shared-metric channel at leading order. Third, there is the identity of the source (Sec.~\ref{sec:energy}): both
effective sources satisfy the weak and null conditions at this order, but the
hybrid one has vanishing radial stress and a density that is the seed mass
suppressed at the horizon, whereas the rotation-curve one has $P_r=-\rho$ and a
density that is not the seed. Seen this way the value of the decoupling is
diagnostic: it puts all of the scheme dependence into $\psi$ and the radial
sector, and so it tells us which observables can discriminate between the
constructions and which cannot.

\section{The Function $\psi(r)$ at $\mathcal{O}(k)$}

The MPD spin--curvature coupling in the Cardoso--Hernquist construction is
controlled entirely by the function
\begin{equation}
  \psi(r) = \sqrt{\frac{r\,f(r)}{r-2m(r)}}\,,
  \label{eq:psi_def}
\end{equation}
which measures the departure from the Birkhoff condition: when $g_{tt}g_{rr}=-1$
one has $f=g$ and $\psi\equiv1$, so $\psi-1$ quantifies precisely how far the
spacetime is from the Birkhoff form. It enters the spin-tensor components
(Appendix~\ref{app:mpd}) and, through them, the linear-in-spin coefficient
\eqref{eq:B_full} of the effective potential, and is therefore
the single function through which the non-Birkhoff structure imprints itself on
the spinning-particle dynamics.
With the hybrid metric:
\begin{equation}
  \left[\psi_{\rm hyb}^{\rm Beta}(r)\right]^2
  = \frac{r\,f_{\rm hyb}^{\rm Beta}}{r - 2m_{\rm hyb}^{\rm Beta}}\,,
\end{equation}
and expanding to $\mathcal{O}(k)$:
\begin{equation}
  \psi_{\rm hyb}^{\rm Beta}(r)
  = 1 + \frac{4\pi k}{r^2\sqrt{h^2+r^2}}
    \left[(2\MBH-r)r - 2\MBH\sqrt{h^2+r^2}\,\arcsinh\frac{r}{h}\right]
    + \mathcal{O}(k^2)\,.
  \label{eq:psi_beta}
\end{equation}
In a metric of Birkhoff form $\psi\equiv1$. Here $\psi-1$ is of order $k$, and
it is through $\psi(6\MBH)$ and $\psi''(6\MBH)$ that the embedding enters the
spin--halo term of the ISCO, Eq.~\eqref{eq:psi_split}.

\section{Energy Conditions for the Hybrid Source}
\label{sec:energy}

The hybrid construction of Sec.~\ref{sec:strategy} is Einstein-consistent in
the weak sense that it solves the field equation \eqref{eq:f_ODE} exactly for
a static anisotropic fluid. This guarantees the existence of \emph{a} source,
but neither its physical admissibility nor its identity with the intended
profile; the latter is the substance of the Bolokhov objection
\eqref{eq:bolokhov}. Here we verify directly that the leading-order
DM source satisfies the weak and null energy conditions (WEC, NEC) for all
$r>2\MBH$ and all halo sizes.

For the metric \eqref{eq:metric_I} with $g(r)=1-2m(r)/r$, the Einstein
equations identify a static anisotropic fluid with radial and tangential
pressures $P_r\neq P_t$,
\begin{align}
  8\pi\rho &= \frac{1-g-r\,g'}{r^2}\,, &
  8\pi P_r &= \frac{g\,f'}{r f}-\frac{1-g}{r^2}\,,
  \label{eq:Tmunu_rho_pr}\\[2pt]
  8\pi P_t &= \frac{g}{4}\!\left(\frac{2f''}{f}-\frac{f'^2}{f^2}
    +\frac{2f'}{rf}\right)
    +\frac{g'}{4}\!\left(\frac{f'}{f}+\frac{2}{r}\right)\,.
  \label{eq:Tmunu_pt}
\end{align}
The NEC requires $\rho+P_r\geq0$ and $\rho+P_t\geq0$; the WEC adds
$\rho\geq0$. We expand \eqref{eq:Tmunu_rho_pr}--\eqref{eq:Tmunu_pt} to
$\mathcal{O}(k)$ using the hybrid mass function and the corresponding
$f(r)$. A structural feature common to both profiles is
\begin{equation}
  P_r^{(1)}\equiv\partial_k P_r\big|_{k=0}=0\,,
  \label{eq:Pr_vanishes}
\end{equation}
so the radial NEC reduces identically to $\rho^{(1)}\geq0$, and WEC and the
radial NEC coincide at this order.

\subsection{Beta profile}

\begin{figure}[t]
\centering
\includegraphics[width=0.62\textwidth]{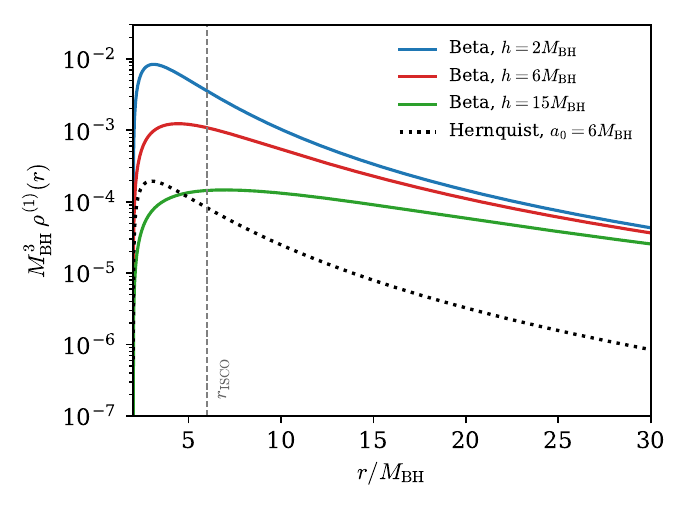}
\caption{Leading-order effective density $\rho^{(1)}(r)$ of the hybrid
source, in units of $\MBH^{-3}$ on a logarithmic scale, for the Beta profile
with $h/\MBH=2,6,15$ [Eq.~\eqref{eq:rho1_beta}, per unit $k$] and for the
Cardoso--Hernquist case with $a_0=6\MBH$ [Eq.~\eqref{eq:rho1_hq}, per unit halo
mass]. The dashed vertical line marks the Schwarzschild ISCO. The density is
positive throughout the exterior and vanishes linearly at the horizon, so the
weak energy condition holds at $\mathcal{O}(k)$ for all configurations shown.}
\label{fig:wec}
\end{figure}

With $m_{\rm hyb}^{\rm Beta}$ from \eqref{eq:m_hyb_beta} and
$f_{\rm hyb}^{\rm Beta}$ from \eqref{eq:f_hybrid_beta}, the
$\mathcal{O}(k)$ density coefficient factorises as
\begin{equation}
  \rho^{(1)}_{\rm Beta}
  = \frac{(r-2\MBH)}
         {r^5(h^2+r^2)^{3/2}}\,
    \Big[\,4\MBH\sqrt{h^2+r^2}\,(h^2+r^2)\,\arcsinh\tfrac{r}{h}
      \;+\; r\big(r^3-6\MBH r^2-4\MBH h^2\big)\Big].
  \label{eq:rho1_beta}
\end{equation}
Positivity is in fact analytic. Since $\arcsinh x\ge x/\sqrt{1+x^2}$ for $x\ge0$
(the difference vanishes at $0$ and has derivative $x^2(1+x^2)^{-3/2}\ge0$), the
bracket in \eqref{eq:rho1_beta} is bounded below by
$4\MBH r(h^2+r^2)+r(r^3-6\MBH r^2-4\MBH h^2)=r^3(r-2\MBH)>0$, for every $h>0$ and
$r>2\MBH$; hence
\begin{equation}
  \rho^{(1)}_{\rm Beta}(r)>0\,,\qquad r>2\MBH\,,
  \label{eq:rho1_beta_pos}
\end{equation}
holds without exception. The behaviour is illustrated in
Fig.~\ref{fig:wec}, which shows $\rho^{(1)}$ across the strong-field region
for several halo sizes alongside the Hernquist case. Since $P_r^{(1)}=0$, Eq.~\eqref{eq:Tmunu_pt} at $\mathcal{O}(k)$ gives
$P_t^{(1)}=\MBH\rho^{(1)}/[2(r-2\MBH)]$, so
$\rho^{(1)}_{\rm Beta}+P_t^{(1)}=\frac{2r-3\MBH}{2(r-2\MBH)}\rho^{(1)}_{\rm Beta}>\rho^{(1)}_{\rm Beta}>0$. Hence the Beta hybrid source obeys the WEC and NEC at
$\mathcal{O}(k)$ throughout the exterior, including at the ISCO radius
$r=6\MBH$ and arbitrarily close to the horizon. These conditions alone do not
separate the two constructions, since the effective source of the
horizon-pinned rotation-curve metric satisfies them at this order as well
(end of this section); what separates them is the source itself.

\subsection{Hernquist profile}
For the Cardoso--Hernquist mass function \eqref{eq:m_hernquist} the same
computation gives
\begin{equation}
  \rho^{(1)}_{\rm Hq}
  = \frac{(r-2\MBH)(2\MBH+a_0)}{2\pi\,r^2(a_0+r)^3}\,,
  \label{eq:rho1_hq}
\end{equation}
which is manifestly positive for $r>2\MBH$; the weak and null conditions hold
there as well, and the expression agrees with Ref.~\cite{Cardoso2022}.

\subsection{Dominant and strong energy conditions}

The weak and null conditions above are the ones the hybrid source satisfies
everywhere outside the horizon. The dominant condition is more restrictive.
With $P_r=0$ the tangential pressure of an Einstein cluster \cite{Einstein1939} is
$P_t=\rho\,m/[2(r-2m)]$, so $P_t\le\rho$ requires $r\ge\tfrac52 m$. At
$\mathcal{O}(k)$ the hybrid source therefore violates the DEC in the shell
$2\MBH<r<\tfrac52\MBH$, where its suppressed density is small but nonzero.
This is the inner-radius bound found by Shen, Wang and Yin \cite{Shen2025}
for truncated Einstein clusters, and the two statements are consistent: the
suppression removes the density smoothly at the horizon but not fast enough
to keep $P_t/\rho$ bounded there. The strong condition
$\rho+P_r+2P_t\ge0$ holds wherever $\rho>0$, since $P_t>0$. The horizon-pinned rotation-curve metric \eqref{eq:fII_def} satisfies the
weak, null and strong conditions at this order as well. Write $f=g=f_0(1+2\Phi_N)$ with
$\Phi_N'=U/r^2$, $\Phi_N(\infty)=0$, where $U=k\hat\mu$ is the seed enclosed
mass, $U,U'\ge0$ and $U/r\to0$. Its mass function is $\MBH+\delta m_{\rm pin}$ with
\begin{equation}
  \begin{split}
  \delta m_{\rm pin}&=-(r-2\MBH)\Phi_N\,,\\
  \delta m_{\rm pin}'&=\frac{2\MBH U}{r^2}+\int_r^\infty\frac{U'(x)}{x}\,dx\ge0\,,\\
  \delta m_{\rm pin}''&=-\frac{4\MBH U}{r^3}-\frac{(r-2\MBH)U'}{r^2}\le0\,,
  \end{split}
  \label{eq:pinned_ec}
\end{equation}
so that $\rho=\delta m_{\rm pin}'/(4\pi r^2)\ge0$, $P_r=-\rho$ and
$P_t=-\delta m_{\rm pin}''/(8\pi r)\ge0$: the radial null condition is saturated, and the
weak, null and strong conditions hold at $\mathcal{O}(k)$ for every such seed,
the Beta profile included. Its density, however, is not the seed: it contains
the nonlocal term $\int_r^\infty U'/x\,dx$. The hybrid density
$(f_0^2U)'/(4\pi r^2)$ is not the seed either, but it is the seed mass
suppressed at the horizon, carried with vanishing radial stress. At this order
the weak, null and strong energy conditions therefore do not discriminate between the two
constructions; the radial stress, the identity of the source and the spin
observables of Secs.~\ref{sec:gyro} and \ref{sec:cross_term} do. One more remark belongs here. The
suppressed source is an effective anisotropic fluid; a \emph{microscopic}
Einstein cluster of collisionless particles on circular orbits must in
addition have subluminal orbital speeds, $2P_t\le\rho$ (cf.\ the remark after Eq.~18 of Ref.~\cite{Shen2025}), which for
$P_t=\rho m/[2(r-2m)]$ requires $r\ge3m$, and bound orbits, which requires
$r\ge4\MBH$. The shell between $2\MBH$ and $4\MBH$ is therefore where the
fluid description and the kinetic one part ways, and it is the reason the
truncated class-(R) sources of Sec.~\ref{sec:spikes} and Table~\ref{tab:lambda}
start at $4\MBH$. A collisionless cluster is, moreover, stable only where its
circular orbits are, which requires $r\ge6\MBH$ at this order
\cite{Toshmatov2026}; the truncated class-(R) sources with $r_{\rm in}<6\MBH$
are therefore admissible as effective fluids rather than as kinetic clusters,
and for $r_{\rm in}\ge6\MBH$ the leading class-(R) shift \eqref{eq:class_shifts}
vanishes, the ISCO acquiring only a constant redshift. These are the
admissibility statements for the hybrid and class-(R) sources.

\section{Combined Spin and Dark Matter ISCO Shift}

For the spinning case at leading order in both $\sbar$ and $k$, the ISCO
conditions involve the full coefficients \eqref{eq:A_full}--\eqref{eq:C_full}
with $\psi$ given by \eqref{eq:psi_beta}.
Before combining spin and dark matter, we recall the spin-only ($k=0$) result.
For a spinning particle in Schwarzschild spacetime, the linear-in-spin
correction to the ISCO radius was obtained by Suzuki and Maeda
\cite{SuzukiMaeda1998} and by Favata \cite{Favata2011}, and given in closed form by Jefremov, Tsupko, and
Bisnovatyi-Kogan \cite{Jefremov2015}:
\begin{equation}
  r_{\rm ISCO}^{\rm Schw}(\sbar)
  = 6\MBH - \frac{2\sqrt{6}}{3}\,\MBH\sbar + \mathcal{O}(\sbar^2)\,.
  \label{eq:rISCO_schw_spin}
\end{equation}
Here $\sbar$ denotes the projection of the particle spin onto the orbital
angular momentum, with $\sbar>0$ corresponding to aligned (prograde) spin;
the coefficient $2\sqrt{6}/3$ is identical to the value $2\sqrt{2/3}$ quoted in
Ref.~\cite{Jefremov2015}, written here in rationalised form. A positive
(prograde) spin therefore moves the ISCO inward, the spin--orbit coupling being
attractive when spin and orbital angular momentum are parallel.

At leading order in both parameters, the shifts add:
\begin{equation}
  r_{\rm ISCO}^{\rm Beta}(k,\sbar)
  = 6\MBH
    - \frac{2\sqrt{6}}{3}\,\MBH\sbar
    - \frac{2304\pi\MBH^3 k}{(36\MBH^2+h^2)^{3/2}}
    + \mathcal{O}(\sbar^2,\,k^2,\,\sbar k)\,.
  \label{eq:rISCO_combined}
\end{equation}
In the orbit itself, the cross term is where the two constructions part ways at the ISCO. Linear-in-spin
motion under the Mathisson--Papapetrou--Dixon equations in a general static
spherically symmetric spacetime is by now a solved problem
\cite{Zalaquett2014,Witzany2024}; all we need from it is the effective radial
potential \eqref{eq:A_full}--\eqref{eq:C_full}. Since $\rISCO$ at
$\mathcal{O}(\sbar k)$ receives contributions from $g_{rr}$ through
\eqref{eq:B_full}--\eqref{eq:C_full}, it is not covered by the degeneracy of
Sec.~\ref{sec:degeneracy}, and we may compute it in closed form for arbitrary
$\mathcal{O}(k)$ perturbations of both metric functions.

\subsection{The $\mathcal{O}(\sbar k)$ Cross-Term}
\label{sec:cross_term}

Write $f=f_0(1+k\varphi)$, $g=f_0(1+k\gamma)$, $f_0=1-2\MBH/r$, so that
$\psi=1+k\,\psi^{(1)}$ with $\psi^{(1)}=(\varphi-\gamma)/2$, and expand
\begin{equation}
  \rISCO = 6\MBH + a_{10}\,\MBH\sbar + a_{01}\,k + a_{11}\,\MBH\sbar k
  + \mathcal{O}(\sbar^2,k^2)\,.
  \label{eq:rISCO_expansion}
\end{equation}
The ISCO is the simultaneous root of $(V,V',V'')=0$ in $(r,\ebar,\jbar)$, with
$V=A\ebar^2+B\ebar+C$ from \eqref{eq:A_full}--\eqref{eq:C_full}. Expanding this
system to second order in $(\sbar,k)$ by the implicit function theorem about the
Schwarzschild ISCO ($r=6\MBH$, $\ebar=2\sqrt2/3$, $\jbar=2\sqrt3$) gives
$a_{10}=-2\sqrt6/3$ [Eq.~\eqref{eq:rISCO_schw_spin}],
$a_{01}=-96\MBH^2[\varphi'(6\MBH)+3\MBH\varphi''(6\MBH)]$
[Eq.~\eqref{eq:universal_general}], and
\begin{equation}
  \begin{aligned}
  a_{11}=\sqrt6\Big[&-\frac{\gamma(6\MBH)}{3}+6\MBH^2\gamma''(6\MBH)\\
  &+\frac{116}{3}\MBH\varphi'(6\MBH)+182\MBH^2\varphi''(6\MBH)
  +144\MBH^3\varphi'''(6\MBH)\Big].
  \end{aligned}
  \label{eq:rsk_formula}
\end{equation}
Three things can be read off \eqref{eq:rsk_formula}. First, it is universal:
it holds for any spherical halo and any embedding at $\mathcal{O}(k)$, provided
$\varphi$ and $\gamma$ are smooth near $6\MBH$ (three and two continuous
derivatives, respectively). Second,
$g_{rr}$ enters only through $\gamma(6\MBH)$ and $\gamma''(6\MBH)$, the first and
third derivatives of $\gamma$ having dropped out. Third, since $a_{11}$ is linear
in $\gamma$, the split into a shared-metric channel and a $\psi$-channel is exact
and does not depend on the profile:
\begin{equation}
  a_{11}=a_{11}\big|_{\gamma=\varphi}
  +\frac{2\sqrt6}{3}\,\psi^{(1)}(6\MBH)-12\sqrt6\,\MBH^2\,\psi^{(1)\prime\prime}(6\MBH)\,.
  \label{eq:psi_split}
\end{equation}
The first term is what a metric of Birkhoff form ($\psi=1$) would predict; the
remaining two make up the $\psi$-channel.

Equation~\eqref{eq:rsk_formula} can be compared with the independent
calculation of Sarkar \cite{Sarkar2026}, who writes
$g_{tt}=-A_0[1+\mathcal{C}a(r)]$ and $g_{rr}=[1+\mathcal{C}b(r)]/A_0$ with
$A_0=f_0$, and obtains the environmental and mixed shifts of the separatrix
at eccentricity $e$. With the identification $\varphi=a$, $\gamma=-b$, the
$e\to0$ limit given in his Eq.~(60) is term by term our $a_{01}$ and
$a_{11}$. For the Cardoso--Hernquist background his mixed shift coincides
with the exact hybrid law \eqref{eq:a11_hyb_exact} below, evaluated on the
Hernquist mass function, for every value of $a_0/\MBH$; for $a_0\gg\MBH$ both
calculations give $-192\,M_H\MBH^2/a_0^2$ for the geodesic shift and
$80\sqrt6\,M_H\MBH^2\sbar/a_0^2$ for the mixed one. His radial
potential carries the factor $1/\sqrt{-g_{tt}g_{rr}}$ in the spin term, as
does ours (Appendix~\ref{app:mpd}). We regard this agreement, between an
eccentric-orbit calculation and a circular one set up differently, as the
strongest check available on \eqref{eq:rsk_formula}: the methods differ, ours
being the implicit-function expansion of the ISCO system $(V,V',V'')=0$ and his
the double-root condition at the periapsis of an eccentric orbit. What follows in this
section, the comparison of embeddings and the dependence on the closure, is
not treated in Ref.~\cite{Sarkar2026}.

\begin{figure}[t]
  \centering
  \includegraphics[width=0.78\linewidth]{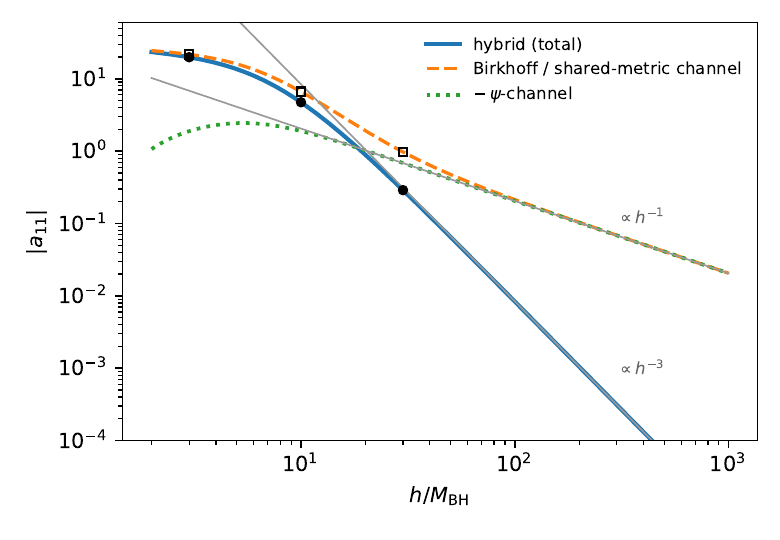}
  \caption{The $\mathcal{O}(\sbar k)$ cross-term coefficient $a_{11}$ for the Beta
  profile as a function of the core radius $h$, Eqs.~\eqref{eq:a11_bir}--\eqref{eq:a11_psi}.
  The Birkhoff (shared-metric) channel decays as $\MBH/h$; the $\psi$-channel is
  its negative at leading order; the hybrid total decays as $(\MBH/h)^3$, i.e.\ as
  the local density $\hat\rho(6\MBH)$. Markers: independent numerical ISCO location at $h/\MBH=3,10,30$. The two thin
straight lines are the asymptotes of Eq.~\eqref{eq:a11_asympt},
$\propto h^{-1}$ and $\propto h^{-3}$.}
  \label{fig:a11}
\end{figure}

For the Beta profile, take $\varphi=-(8\pi/r)\arcsinh(r/h)$ from Eq.~\eqref{eq:f_hybrid_beta} and
$\gamma_{\rm hyb}=-2(r-2)\hat\mu(r)/r^2$ (units $\MBH=1$),
$\hat\mu=4\pi[\arcsinh(r/h)-r/\sqrt{h^2+r^2}]$, in units $\MBH=1$ and with
$Q\equiv\sqrt{h^2+36}$, $\mathcal{A}\equiv\arcsinh(6/h)$:
\begin{align}
  a_{11}^{\rm Birkhoff}&=\frac{4\sqrt6\,\pi\big[(h^6+108h^4+3888h^2+46656)\mathcal{A}
  +(2520h^2+44064)Q\big]}{9\,(h^2+36)^3}\,,
  \label{eq:a11_bir}\\[4pt]
  a_{11}^{\rm hybrid}&=\frac{20\sqrt6\,\pi\big[(h^4+72h^2+1296)\,Q\mathcal{A}
  -6h^4+972h^2+19440\big]}{27\,Q\,(h^2+36)^2}\,,
  \label{eq:a11_hyb}\\[4pt]
  a_{11}^{\psi}&=a_{11}^{\rm hybrid}-a_{11}^{\rm Birkhoff}
  =\frac{8\sqrt6\,\pi\big[(h^4+72h^2+1296)\,Q\mathcal{A}
  -15h^4-1350h^2-17496\big]}{27\,Q\,(h^2+36)^2}\,.
  \label{eq:a11_psi}
\end{align}
(In the convention of \eqref{eq:rISCO_expansion}, where $k$ is a length,
$a_{11}$ has the dimension of inverse length; the numbers quoted are in units
$\MBH=1$.) Numerically, $a_{11}^{\rm hybrid}=19.85,\,4.739,\,0.2892$ and
$a_{11}^{\rm Birkhoff}=21.74,\,6.640,\,0.9746$ at $h/\MBH=3,10,30$; both are
positive, so dark matter weakens the inward pull of aligned spin. At large $h$
the three coefficients behave as
\begin{equation}
\begin{split}
  a_{11}^{\rm Birkhoff}&=\frac{8\sqrt6\pi}{3h}+\mathcal{O}\!\Big(\frac{\MBH^2}{h^3}\Big),
  \qquad
  a_{11}^{\psi}=-\frac{8\sqrt6\pi}{3h}+\mathcal{O}\!\Big(\frac{\MBH^2}{h^3}\Big),\\
  a_{11}^{\rm hybrid}&=\frac{3280\sqrt6\pi}{3}\frac{\MBH^2}{h^3}+\mathcal{O}\!\Big(\frac{\MBH^4}{h^5}\Big).
\end{split}
  \label{eq:a11_asympt}
\end{equation}
Before taking the limit it is worth recording the exact hybrid law, obtained by
inserting the class-(N) kernel $\varphi'=2\hat\mu/r^2$ and
$\gamma_{\rm hyb}$ into \eqref{eq:rsk_formula} for an arbitrary seed profile:
\begin{equation}
  a_{11}^{\rm hybrid}=\sqrt6\Big[\frac{5\,\hat\mu(6\MBH)}{27\MBH}
  +1040\pi\MBH^2\hat\rho(6\MBH)+960\pi\MBH^3\hat\rho'(6\MBH)\Big]\,,
  \label{eq:a11_hyb_exact}
\end{equation}
with $M_{\rm DM}=k\hat\mu$, $\rho=k\hat\rho$. Unlike the geodesic law
\eqref{eq:local_identity}, the enclosed mass does not cancel here; the
cored-limit coefficient below follows from $\hat\mu(6\MBH)\to288\pi\MBH^3\hat\rho(6\MBH)$
and $\hat\rho'\to0$ when $h\gg\MBH$.
What happens at large $h$ is, to us, the central result of this section: the
$\psi$-channel cancels the shared-metric channel at leading order (Fig.~\ref{fig:a11}). In the
rotation-curve metric the spin--halo coupling is long-range, $\propto k\MBH/h$,
and sensitive to the halo as a whole; in the hybrid it is controlled by the local
density, since $\rho(6\MBH)\to k/h^3$:
\begin{equation}
  \Delta r_{sk}\;\simeq\;\frac{3280\sqrt6\,\pi}{3}\,\MBH^3\,\rho(6\MBH)\,\sbar
  \qquad (h\gg\MBH)\,,
  \label{eq:local_identity_spin}
\end{equation}
which is the spin-sector counterpart of \eqref{eq:local_identity}. It is a smooth-core statement; for cusps and spikes the exact law \eqref{eq:a11_hyb_exact} applies and the enclosed mass does not drop out. The
$\psi$-channel is thus not a small correction but an $\mathcal{O}(1)$ effect
(10\%, 40\% and over 200\% of $a_{11}^{\rm hybrid}$ at $h/\MBH=3,10,30$). As for
the long-range term, we stress that it belongs to the rotation-curve metric,
whose $g_{rr}$ is simply set to $1/f$ rather than obtained from the Einstein equations with a
stated source; a Birkhoff-form metric solved consistently with $P_r=-\rho$, as in
Ref.~\cite{KonoplyaZhidenko2026}, is a different object and would have to be
examined on its own. In this sense, then, spinning-particle dynamics discriminates
between the constructions where the orbital observables of circular geodesics cannot.

Combining, the ISCO of a spinning particle in the hybrid Beta spacetime is
\begin{equation}
  \rISCO=6\MBH-\frac{2\sqrt6}{3}\MBH\sbar-\frac{2304\pi\MBH^3k}{(36\MBH^2+h^2)^{3/2}}
  +a_{11}^{\rm hybrid}\,\MBH\sbar k+\mathcal{O}(\sbar^2,k^2)\,,
\end{equation}
with $a_{11}^{\rm hybrid}$ given by \eqref{eq:a11_hyb}. Two remarks on the
status of this term. First, for an extreme-mass-ratio system the secondary's
spin is $\sbar=\chi_2\,q$ with $q=m/\MBH$ the mass ratio and $|\chi_2|\le1$, so
the cross-term is $\mathcal{O}(qk)$ (environmental effects on inspirals with a
spinning secondary are treated in Ref.~\cite{Lui2026}): the same order in $q$ as the conservative
self-force correction to the ISCO \cite{BarackSago2009}, and a factor $q^{-1}$ below the
primary-spin--halo cross-term $\mathcal{O}(\chi_1k)$ of a rotating central
hole, which is the subject of the continuation discussed in
Sec.~\ref{sec:conclusions}. Its role here is as a geometric diagnostic of the
embedding, not as the leading spin effect in an astrophysical inspiral.
Second, $a_{11}$ is bilinear, first order in $\sbar$ and in $k$, whereas the
spin-induced quadrupole enters the MPD dynamics at $\mathcal{O}(\sbar^2)$; the
coefficient is therefore independent of the internal structure of the
secondary. Like every radius in this paper, it refers to the
Tulczyjew--Dixon centroid in the pole--dipole approximation. For circular
equatorial orbits in Schwarzschild, the Mathisson--Pirani and
Ohashi--Kyrian--Semer\'ak conditions give the same ISCO radius as the
Tulczyjew--Dixon one at linear order in the spin, with differences starting at
$\mathcal{O}(\sbar^2)$ \cite{Timogiannis2021}; we have not checked whether the
same holds for the $\mathcal{O}(\sbar k)$ cross-term.

\section{Varying the closure: two critical radial stresses}
\label{sec:lambda_spin}

Equation~\eqref{eq:class_shifts} shows that the leading geodesic ISCO shift
vanishes at a critical closure $\lambda_c^{\rm geo}=-C_\rho/C_p$, at which the
ISCO radius of a geodesic does not move at $\mathcal{O}(k)$ \cite{Deng2026}. It
is the radius that is unmoved, not the orbit: with the radius fixed, the
orbital frequency at the ISCO still shifts by
$\delta\Omega/\Omega=\tfrac{k}{2}\,[\varphi+12\MBH\varphi']_{6\MBH}$, which is
generically nonzero, so the halo is not invisible to geodesics there. One
naturally wonders whether the spin-dependent part of the ISCO radius vanishes
at the same closure. In general it does not.

The mass function fixes $g_{rr}$ irrespective of the stress, so
$\gamma=-2\mu/(r-2\MBH)$ is independent of $\lambda$ and only $\varphi$ carries
the closure. The universal cross-term \eqref{eq:rsk_formula} is therefore also
linear in $\lambda$,
\begin{equation}
\begin{split}
  a_{11}&=A_\rho+\lambda A_p\,,\qquad
  A_\rho=\frac{\sqrt6}{4}\big[25\mu'+60\MBH\mu''\big]_{6\MBH},\\
  A_p&=\frac{\sqrt6}{12}\big[67\mu'+660\MBH\mu''+864\MBH^2\mu'''\big]_{6\MBH},
\end{split}
  \label{eq:a11_lambda}
\end{equation}
with a critical closure of its own,
\begin{equation}
  \lambda_c^{\rm spin}=-\frac{A_\rho}{A_p}
  =-\frac{3\big[25\mu'+60\MBH\mu''\big]}{67\mu'+660\MBH\mu''+864\MBH^2\mu'''}\bigg|_{6\MBH}\,.
  \label{eq:lambda_c_spin}
\end{equation}
Equation~\eqref{eq:a11_lambda} holds for an arbitrary mass function: the
$\mu(6\MBH)$ terms contributed by $\gamma$, $\varphi''$ and $\varphi'''$ cancel
identically, as the $\hat\mu$ terms do in the geodesic class-(N) law.
(This is consistent with the $\hat\mu(6\MBH)$ term of the hybrid law
\eqref{eq:a11_hyb_exact}: there the formula is written in terms of the seed
mass $\hat\mu$, and $\mu=(1-2\MBH/r)^2\hat\mu$ reintroduces $\hat\mu(6\MBH)$
through the derivatives of the suppression factor, with weight
$\tfrac{25}{4}\sigma'(6\MBH)+15\MBH\sigma''(6\MBH)=5/(27\MBH)$ for
$\sigma=(1-2\MBH/r)^2$.) Two structural differences from the geodesic case are visible in
\eqref{eq:a11_lambda}. First, $A_\rho$ contains no $\mu(6\MBH)$ term: the spin
cross-term at vanishing radial stress is blind to the enclosed halo mass and
responds only to the local density and its gradients, which is the
$\mathcal{O}(\bar s)$ counterpart of the locality noted in
Sec.~\ref{sec:cross_term}. Second, $A_p$ involves $\mu'''$, i.e.\ $\rho''$,
which the geodesic coefficient $C_p$ does not: the spin sector probes one more
derivative of the stress profile.

\begin{table}[t]
\centering
\renewcommand{\arraystretch}{1.4}
\begin{tabular}{lccccc}
\toprule
Profile & $C_\rho+\lambda C_p$ & $a_{11}/\sqrt6$ &
$\lambda_c^{\rm geo}$ & $\lambda_c^{\rm spin}$ & $a_{11}$ at $\lambda_c^{\rm geo}$\\
\midrule
Hernquist (trunc.) & $-120-336\lambda$ & $55+\tfrac{397}{3}\lambda$ & $-5/14$ & $-165/397$ & $18.954$\\
NFW (trunc.) & $-60-168\lambda$ & $\tfrac{55}{2}+\tfrac{397}{6}\lambda$ & $-5/14$ & $-165/397$ & $9.477$\\
Plummer (trunc.) & $-368-1296\lambda$ & $195+651\lambda$ & $-23/81$ & $-65/217$ & $24.858$\\
Hernquist (untr.) & $-216-432\lambda$ & $105+177\lambda$ & $-1/2$ & $-35/59$ & $40.417$\\
Jaffe (trunc.) & $-24\ln\tfrac32-20\lambda$ & $\tfrac{15}{4}+\tfrac{191}{36}\lambda$ & $-0.4866$ & $-135/191$ & $2.862$\\
\bottomrule
\end{tabular}
\caption{Geodesic and spin responses to the radial-stress closure
$P_r=\lambda\rho$, for the profiles of Ref.~\cite{Deng2026} with the linear depletion factor
$(1-4\MBH/r)\,\Theta(r-4\MBH)$ multiplying the bare power law, i.e.\
$\mu'\propto r^{2-\gamma}(1-4\MBH/r)$ (for $\gamma=1$, $\mu\propto(r-4\MBH)^2$);
and the untruncated Hernquist profile, whose leading mass function is
$\mu=x^2$ in the units of the truncated Hernquist row, $\mu=(x-4)^2$
(Schwarzschild background, $\MBH=1$, leading order in
$\MBH/a_0$). The geodesic column reproduces Ref.~\cite{Deng2026}; in
particular $\lambda=-1$ and $\lambda=0$ give their $C_2=216$ and $C_3=-120$ for
the Hernquist profile. The two critical closures differ in every row, and the last
column gives the spin--halo cross-term surviving at the closure where the
geodesic shift vanishes. Hernquist and NFW share both critical values because
their linearly truncated mass functions differ only by normalisation near
$6\MBH$. All entries were checked against a direct numerical location of the
ISCO of the full linear-in-spin potential.}
\label{tab:lambda}
\end{table}

\begin{figure}[t]
  \centering
  \includegraphics[width=0.72\linewidth]{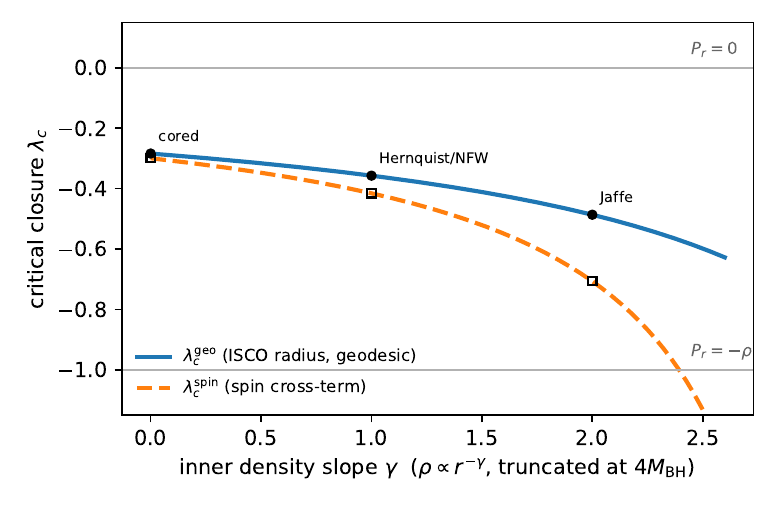}
  \caption{The two critical closures as functions of the inner density slope,
  for $\rho\propto r^{-\gamma}(1-4\MBH/r)$ with the linear depletion of
  Table~\ref{tab:lambda} (not the cubic factor of the SFW spike of
  Sec.~\ref{sec:spike}, whose local derivatives differ). The separation
  is generic: it is smallest for cored profiles ($0.016$ at $\gamma=0$) and
  grows with the cusp; for $\gamma>2.39$ the spin critical closure falls
  below $\lambda=-1$, so no radial stress between the Einstein-cluster and the
  $f=g$ limits can switch the spin cross-term off. The canonical spike slope
  $\gamma=7/3$ lies just inside, at $\lambda_c^{\rm spin}=-0.94$. Markers: the profiles of
  Table~\ref{tab:lambda}.}
  \label{fig:lambda_c}
\end{figure}

Table~\ref{tab:lambda} evaluates \eqref{eq:class_shifts} and
\eqref{eq:a11_lambda} for five cases built on the profiles of Ref.~\cite{Deng2026}. In every
case $\lambda_c^{\rm spin}\neq\lambda_c^{\rm geo}$, and the separation is
largest for the cuspy Jaffe profile ($-0.707$ against $-0.487$). At the
critical closure of the geodesic sector the spin cross-term is nonzero and
not parametrically small. Figure~\ref{fig:lambda_c} shows that this is not a property of the five
profiles chosen: along the one-parameter family $\rho\propto r^{-\gamma}(1-4\MBH/r)$ the
two critical closures do not meet. This is not guaranteed for arbitrary mass
functions, since both closures depend only on the local jet of $\mu$ at $6\MBH$;
what can be shown is the following. For a pure power law $\mu\propto r^{p}$,
$\lambda_c^{\rm geo}=-3(p-1)/[p(2p-1)]$ and
$\lambda_c^{\rm spin}=-15(2p+3)/(24p^2+38p+5)$, and the two coincide only at the
single positive root of $4p^3-6p^2-18p-5$, $p\simeq3.09$, which corresponds to a
density \emph{rising} outwards; for every positive, non-increasing power-law density
($0<p\le3$) for which both critical values are finite they are distinct. In the linearly depleted family of
Fig.~\ref{fig:lambda_c}, for cusps steeper than $\gamma=2.39$
the spin cross-term cannot be cancelled by any closure in the interval
$-1\le\lambda\le0$, on which the radial null energy condition $\rho+P_r\ge0$ holds for non-negative density; the canonical spike slope $\gamma=7/3$ lies just inside that
bound, with $\lambda_c^{\rm spin}=-0.94$ against $\lambda_c^{\rm geo}=-0.56$ (for
the linear depletion; the cubic SFW factor of Sec.~\ref{sec:spike} shifts both
values and is treated there in class (R)).
 As a worked example, take the first row of Table~\ref{tab:lambda}, the
truncated Hernquist profile. Here and below
$\Delta r_{\rm ISCO}\equiv\rISCO(k,\sbar)-\rISCO(0,\sbar)$ is the halo-induced
shift relative to a vacuum orbit of the same spin, with $\sbar$ the signed
spin projection of Appendix~\ref{app:mpd}:
\begin{equation}
  \lambda=\lambda_c^{\rm geo}=-\tfrac{5}{14}:\qquad
  \Delta r_{\rm ISCO}\big|_{\bar s=0}=0\,,\qquad
  \Delta r_{\rm ISCO}=18.95\,k\,\bar s+\mathcal{O}(k^2,\bar s^2)\,,
\end{equation}
verified to ten digits against a direct numerical ISCO computation (the
geodesic shift returns $-4\times10^{-10}$ there). At the radial pressure for
which the first-order shift of the spinless ISCO radius vanishes, the mixed
spin--halo displacement of the ISCO thus remains finite. This is, we think,
the clearest form in which the point of the paper can be put: the spin--orbit
coupling carries information about the source that is independent of what the
geodesic ISCO radius carries, and its zero generally lies elsewhere.

A caveat on the sources of Table~\ref{tab:lambda} is in order. For a density
that switches on linearly at an inner edge, $\rho=C(r-r_{\rm i})+\dots$, the
constant closure gives $\rho+P_t\to\lambda r_{\rm i}C/2$ at the edge, so the
tangential null energy condition fails just outside it for every $\lambda<0$;
for the truncated Hernquist row at $\lambda=-5/14$ it fails in
$4\MBH<r<4.76\MBH$. This is a property of the constant closure combined with a
sharp onset, shared by the models of Ref.~\cite{Deng2026}; it does not affect
the orbital coefficients, which depend only on the local derivatives of $\mu$ at
$6\MBH$. Nor does the split between the two critical closures depend on it.
Take instead the closure $P_r=\lambda\,(1-4\MBH/r)\,\rho$, which vanishes
together with its first derivative at the edge, and the depleted Hernquist mass
function $k\mu=M_h\,[(r-4\MBH)/(r+h)]^2$. Since the ratio $P_r/\rho$ now varies
with radius, Eqs.~\eqref{eq:class_shifts} and \eqref{eq:a11_lambda}, which
assume a constant ratio, do not apply as printed; the coefficients below
follow from inserting the kernel \eqref{eq:kernel} with this $P_r$ directly in
\eqref{eq:universal_general} and \eqref{eq:rsk_formula}. Then, at first order in the halo mass,
$\rho+P_r>0$ and $\rho+P_t>0$ everywhere outside the edge for
$-1\le\lambda\le0$ (the ratio $(\rho+P_t)/\rho$ is affine in $\lambda$ and
positive at both ends), and for $h=30\MBH$ the geodesic radius shift vanishes at
$\lambda=-63/85$ while the spin cross-term vanishes at $\lambda=-75/107$, with
$\Delta r_{\rm ISCO}=-\tfrac{61\sqrt6}{29160}\,M_h\,\bar s\simeq-0.0051\,M_h\,\bar s$
surviving at the former. Within this family the two zeros are distinct except
at one isolated halo scale. At $\lambda=\lambda_c^{\rm geo}$ the spin--halo
coefficient is proportional to $415b^3-2718b^2-36396b-77544$, $b=h/\MBH$, whose
single positive root $b\simeq13.854$ gives a common zero at
$\lambda\simeq-0.798$, inside the admissible interval; there both first-order
halo coefficients of the ISCO radius vanish and only the vacuum spin shift
\eqref{eq:rISCO_schw_spin} remains. For every other $h$ the two closures
differ, the surviving term changing sign across that point
($+0.0045\,M_h\,\bar s$ at $h=12\MBH$, $-0.0051\,M_h\,\bar s$ at $h=30\MBH$).
The two zeros therefore generally differ, even for a source that satisfies the
weak and null energy conditions throughout, but their separation is not
guaranteed by the energy conditions.

\section{Beyond dark matter: the same formulas for any static deformation}
\label{sec:beyond}

Nothing in Secs.~\ref{sec:general} and \ref{sec:cross_term} used the fact that
$\varphi$ and $\gamma$ came from a dark matter halo. The universal formulas
\eqref{eq:universal_general} and \eqref{eq:rsk_formula} apply to any static,
spherically symmetric deformation $f=f_0(1+\epsilon\varphi)$,
$g=f_0(1+\epsilon\gamma)$ with a small parameter $\epsilon$, whatever its origin:
a cosmological constant, a charge, a Lorentz-violating vector field, a quantum
correction. Appendix~\ref{app:beyond} applies them to six such backgrounds
(Table~\ref{tab:beyond}). Three of them have known geodesic ISCO shifts and
serve as a check on the formulas; the spin cross-terms we obtain are, to our
knowledge, not available in closed form elsewhere. Every entry there was checked against a direct root-finding of the
full ISCO conditions on the exact metric (see the data-availability statement).

Two structural facts organise the results. First, for any $f=g$ background
$\psi\equiv1$, so $\psi^{(1)}=0$ and the $\psi$-channel of \eqref{eq:psi_split}
vanishes identically: the spin--deformation cross-term is entirely
shared-metric. By the kernel \eqref{eq:kernel} such backgrounds carry
$P_r=-\rho$ (the relation \eqref{eq:bolokhov} is not specific to rotation-curve
metrics but to the Birkhoff form itself). Second, a deformation of $g_{rr}$
alone, $\varphi=0$, is invisible to every circular-geodesic observable
(Sec.~\ref{sec:degeneracy}) and is seen only through the
$\psi$-channel, $a_{11}=\sqrt6\,[-\gamma(6\MBH)/3+6\MBH^2\gamma''(6\MBH)]$.

One case deserves to be kept in the text. The Bumblebee background is the one where circular geodesics are blind and spinning
particles are not. The Bumblebee black hole of Casana \emph{et al.}
\cite{Casana2018}, $f=f_0$ and $g=f_0/(1+\ell)$, carries the Lorentz-violating
parameter $\ell$ only in $g_{rr}$ and leaves $g_{tt}$ untouched, so by the degeneracy of Sec.~\ref{sec:degeneracy} the ISCO radius,
energy, angular momentum and frequency of geodesics are all exactly those of
Schwarzschild at $\mathcal{O}(\ell)$. A spinning particle sees $\ell$ through the
$\psi$-channel alone:
\begin{equation}
  \rISCO^{\rm Bumblebee}=6\MBH-\frac{2\sqrt6}{3}\,\MBH\sbar\Big(1-\frac{\ell}{2}\Big)+\mathcal{O}(\sbar^2,\ell^2)\,,
  \label{eq:bumblebee_isco}
\end{equation}
i.e.\ the spin shift is reduced by the factor $(1-\ell/2)$. In this case one
can say more: since $f=f_0$ carries no $\ell$, the parameter enters the
linear-in-spin potential \eqref{eq:A_full}--\eqref{eq:C_full} only through
$\sbar/\psi=\sbar/\sqrt{1+\ell}$, so that
$\rISCO=6\MBH-\tfrac{2\sqrt6}{3}\MBH\sbar/\sqrt{1+\ell}+\mathcal{O}(\sbar^2)$
to all orders in $\ell$. That a constant deformation of $g_{rr}$ leaves the
geodesic separatrix in place and acts as a renormalisation of the spin was
also noted, for eccentric orbits, in Ref.~\cite{Sarkar2026}. The ISCO of spinning particles around the charged
Bumblebee black hole has been obtained numerically by Li, Zhu and Yang
\cite{Li2026}; the radii plotted in their Fig.~7 (aligned spin moving outwards
with $\ell$, anti-aligned inwards, and the spinless ISCO moving slightly inwards
through the charge term) are reproduced in trend, and in magnitude to within the $\mathcal{O}(\sbar^2)$ and
higher-order charge terms neglected here, by this formula combined with the
Reissner--Nordstr\"om row of Table~\ref{tab:beyond}. This is the
cleanest illustration of the paper's thesis: the orbital observables of
circular geodesics cannot see a deformation of $g_{rr}$, and the spin can,
through the precession rate \eqref{eq:gyro_R}, which is here
$\sqrt{(1-3\MBH/r)/(1+\ell)}$ at every radius, and through the spin--orbit
shift of the ISCO. A consistency check: the global monopole is,
after a rescaling of $t$ and of $\MBH$, a Bumblebee-type deformation with
$\ell=8\pi\eta^2$; the monopole and Bumblebee rows of Table~\ref{tab:beyond} share $a_{11}=\sqrt6/3$ because $\MBH\sbar=S/m$ is invariant
under $\MBH\to\MBH/(1-\epsilon)$, so the Bumblebee result
$-\tfrac{2\sqrt6}{3}\tilde\MBH\tilde{\bar s}(1-\ell/2)$ maps to
$-\tfrac{2\sqrt6}{3}\MBH\sbar+\tfrac{\sqrt6}{3}\epsilon\MBH\sbar$ with no change
in the $\epsilon\sbar$ coefficient.

In practice, for a static and spherically symmetric deformation of
Schwarzschild it suffices to evaluate $\varphi',\varphi'',\varphi'''$ and
$\gamma,\gamma''$ at $r=6\MBH$: \eqref{eq:universal_general} and
\eqref{eq:rsk_formula} then give the two shifts, and \eqref{eq:psi_split}
tells how much of the second is due to the departure from the Birkhoff form.
If the deformation is sourced by a fluid with known enclosed mass and radial
stress, then for the constant closure $P_r=\lambda\rho$
\eqref{eq:class_shifts} and \eqref{eq:a11_lambda} give both responses in terms
of the mass function alone, and for a general radial stress one inserts the
kernel \eqref{eq:kernel} in the two universal formulas. For Kerr-like generalisations the analogous quantity is the dragging
coefficient, which we leave to future work.

\section{Conclusions and Outlook}
\label{sec:conclusions}

\begin{table}[h!]
\centering
\renewcommand{\arraystretch}{1.55}
\footnotesize\begin{tabular}{p{2.9cm}ccp{1.8cm}cp{2.4cm}p{2.4cm}}
\toprule
Metric & $\psi$ & $f=g$ & kernel class & $P_r$ &
  $\rISCO$, $\eISCO$, $\jISCO$ & spin cross-term \\
\midrule
Schwarzschild & $1$ & yes & --- & --- & Schwarzschild & $0$ \\[2pt]
Cardoso--Hernquist & $\neq 1$ & no & (N) & $0$ &
  \multirow{3}{*}{\emph{identical}} & local \\[2pt]
Horizon-pinned rot.-curve, Eq.~\eqref{eq:fII_def} & $1$ & yes & (N) & $-\rho$ \cite{Bolokhov2026} &
   & long-range \\[2pt]
\textbf{Hybrid (this work)} & $\neq 1$ & \textbf{no} & (N) & $\mathbf{0}$ &
   & \textbf{local} \\[2pt]
Bare Einstein cluster & $\neq1$ & no & (R) & $0$ &
  shifted ($3/2$ for a broad core) & local, Eq.~\eqref{eq:a11_lambda} \\[2pt]
Additive rot.-curve \cite{Xu2018,Liu2024} & $1$ & yes & none (kernel not Newtonian) & $-\rho$ &
  long-range, opposite sign & long-range, same $\MBH/h$ term \\
\bottomrule
\end{tabular}
\caption{Comparison of metric schemes. The kernel class is defined by
\eqref{eq:kernel}. At fixed seed density profile, all class-(N) metrics share
$g_{tt}$ at $\mathcal{O}(k)$ and therefore predict identical ISCO radius, energy
and angular momentum
(Sec.~\ref{sec:degeneracy}); they are separated by the radial pressure
and the identity of the source (Sec.~\ref{sec:energy}), and by the
spin--halo cross-term, which is local for the hybrid construction (for a broad,
smooth core, Eq.~\eqref{eq:local_identity_spin}; the exact law
\eqref{eq:a11_hyb_exact} retains the enclosed seed mass) and
long-range, $\propto k\MBH/h$, for the Birkhoff one (Sec.~\ref{sec:cross_term}).
A bare Einstein cluster lies in class (R) and generally gives a different
ISCO shift, whose ratio to the class-(N) value is $3/2$ for a broad constant-density core
($h\gg\MBH$), $9(p-1)/(4p)$ for an inner power law $\mu\propto r^p$ (unity at $p=9/5$), and
$\simeq2$ for the steep SFW spike.}
\label{tab:comparison}
\end{table}

Throughout this paper we have asked a single question of black holes embedded
in dark matter halos: which observables see the embedding, and which see only
the halo? Since the answer is spread over several sections and several
formulas, it is worth collecting it here in order, with the numbers that go
with it. Table~\ref{tab:comparison} summarises the same material scheme by
scheme.

The first result is a negative one. To first order
in the halo mass $k$, the radius, energy and angular momentum of the ISCO, the
orbital frequency of any circular orbit, and the photon sphere are all
functionals of $g_{tt}$ alone (Sec.~\ref{sec:degeneracy}). This means
that, within a kernel class, the ISCO is a calibrator of the halo and not a
discriminator between embeddings: the hybrid metric of Sec.~\ref{sec:hybrid} and the horizon-pinned
rotation-curve metric \eqref{eq:fII_def} share $g_{tt}$ at $\mathcal{O}(k)$,
Eq.~\eqref{eq:f_hybrid_beta}, and so they predict the same ISCO shift,
$-2304\pi\MBH^3k/(36\MBH^2+h^2)^{3/2}$ for the Beta profile, down to the
transcendental terms in the ISCO energy. Had we stopped at the geodesic ISCO,
as much of the literature does, the two constructions would have looked
identical.

The second result says what $g_{tt}$ is at this order and why the two share
it. The $\mathcal{O}(k)$ content of the Einstein equations is the single
kernel \eqref{eq:kernel}, built from the enclosed mass and the radial stress,
and embeddings fall into classes according to it. The hybrid metric reaches
the Newtonian kernel because the suppression factor $(1-2\MBH/r)^2$ cancels
the relativistic denominator exactly; the rotation-curve metric reaches it by
fixing $g_{tt}$ from the rotation curve, at the price of a source with
$P_r=-\rho$, which is Jacobson's theorem and the substance of Bolokhov's
criticism \cite{Jacobson2007,Bolokhov2026}. The degeneracy of the first
result is therefore a degeneracy at fixed seed profile and not at fixed
physical source. A bare Einstein cluster, with no suppression, lies in a
different class and its ISCO shift is $3/2$ times the class-(N) value for a broad
constant-density core, and $9(p-1)/(4p)$ times that value for an inner power law
$\mu\propto r^p$; with
the closure $P_r=\lambda\rho$ the shift becomes the linear law
\eqref{eq:class_shifts}, which is the Schwarzschild case of the response
criterion of Deng, Liu and Guo \cite{Deng2026} and reproduces their numbers
($216$ and $-120$ for the truncated Hernquist profile), while the class-(R)
law reproduces the low-compactness shifts of Fonseca \emph{et al.}
\cite{Fonseca2026}. We regard this part of the paper as a recovery of known
results, now placed on a common footing.

The third result concerns the source itself, which is where the two routes
into the Newtonian class part ways. The hybrid source satisfies the weak and
null energy conditions everywhere outside the horizon, for the Beta profile by
the factorised form \eqref{eq:rho1_beta} and for the Hernquist profile by
Eq.~\eqref{eq:rho1_hq}; it fails the dominant condition only in the shell
$2\MBH<r<\tfrac52\MBH$, in agreement with the inner-radius bound of Shen,
Wang and Yin \cite{Shen2025}; and it satisfies the strong condition wherever
$\rho>0$. The horizon-pinned rotation-curve source satisfies the weak, null
and strong conditions at this order as well, with the radial null condition
saturated; what distinguishes it is a radial stress $P_r=-\rho$ and a density
that is not the seed. The weak, null and strong energy conditions therefore do not separate the
schemes at this order; the source and the spin observables do.

The fourth result is the universal form of the geodesic shift. Linearising the
ISCO condition gives $\delta r=-96k\MBH^2[\varphi'+3\MBH\varphi'']_{6\MBH}$ for
any perturbation of $g_{tt}$, and for a halo with Newtonian potential
$-(4\pi k/r)Q$ this collapses, through the Poisson equation, to the density of
the seed profile at the orbit, $\Delta r=-2304\pi\MBH^3\rho(6\MBH)$. The shift
is therefore algebraic in the halo parameters however transcendental the
enclosed mass may be, which is what the cancellation of $\arcsinh(6\MBH/h)$ in
the Beta result was telling us; we checked it to fifty digits for the Beta,
Burkert \cite{Burkert1995} and Navarro--Frenk--White \cite{NFW1996} profiles.
For any cored profile the value is
$-2304\pi\rho_0\MBH^3$ when $h\gg\MBH$. For spikes the law is the class-(R)
one and it becomes an on/off test of the capture boundary: a Gondolo--Silk
spike, cut at $8\MBH$, gives zero, while the Sadeghian--Ferrer--Will spike, cut
at $4\MBH$, gives $\mathcal{C}(7/3)\simeq-171.3$ in the units of
Eq.~\eqref{eq:spike_shift}, about twice what a class-(N) embedding would give.

The fifth result concerns spinning particles and is the reason for the
title. The spin--halo cross-term of the ISCO radius obeys a second universal
formula, Eq.~\eqref{eq:rsk_formula}, in which $g_{rr}$ enters only through
$\gamma(6\MBH)$ and $\gamma''(6\MBH)$, and which splits exactly into a
shared-metric channel and a $\psi$-channel, Eq.~\eqref{eq:psi_split}. The
formula itself was obtained independently by Sarkar \cite{Sarkar2026} as the
circular limit of an eccentric-orbit calculation, and the two agree. What we
add is its use as a discriminant between embeddings. For the
Beta profile the hybrid and rotation-curve values are close at small cores
($19.85$ against $21.74$ at $h=3\MBH$) and far apart at large ones ($0.289$
against $0.975$ at $h=30\MBH$), because the $\psi$-channel cancels the
shared-metric channel at leading order in $\MBH/h$. What survives in the
consistent embedding is the local law
$\Delta r_{sk}\simeq\frac{3280\sqrt6\pi}{3}\MBH^3\rho(6\MBH)\,\bar s$,
the spin-sector counterpart of the geodesic one, whereas the rotation-curve
metric keeps a coupling to the halo as a whole, $\propto k\MBH/h$. That the
consistent embedding is local in both sectors, while the rotation-curve one is
not, is the sharpest statement we can make about the difference between them,
and it is a statement that the orbital observables of circular geodesics
cannot make. The geodetic precession of a gyroscope makes it one order lower
in the spin and at every radius, Eq.~\eqref{eq:gyro_meff}: with vanishing
radial stress the precession is that of Schwarzschild with the enclosed mass,
while the Birkhoff form carries a deficit of the order of the halo
compactness, $-4\pi k/h$ for the Beta profile.

The sixth result, which we believe to be new, follows from the fifth once the closure is let vary. With
$P_r=\lambda\rho$ the geodesic shift vanishes at $\lambda_c^{\rm geo}$ and the
spin cross-term at $\lambda_c^{\rm spin}$, Eqs.~\eqref{eq:class_shifts} and
\eqref{eq:lambda_c_spin}, and the two generally differ: they are distinct for
every profile of Table~\ref{tab:lambda} and, for pure power laws, for every
density that does not rise outwards and has both critical values finite, while in the smooth depleted Hernquist
family of Sec.~\ref{sec:lambda_spin} they coincide at one isolated halo scale,
$h\simeq13.85\MBH$. For the truncated
Hernquist profile they are $-5/14$ and $-165/397$, and at the first of them
the spin cross-term is $18.95\,k\,\bar s$, which is not parametrically
small. For cusps steeper than $r^{-2.39}$ (with the linear depletion of
Fig.~\ref{fig:lambda_c}) the spin critical closure lies
outside the interval $-1\le\lambda\le0$ altogether. At the radial pressure for
which the spinless ISCO radius does not move, the spin--halo displacement of
the ISCO remains finite; this is the clearest form in which the point of the
paper can be put. It holds also for a closure that vanishes smoothly at the
inner edge and whose source satisfies the weak and null energy conditions
everywhere ($-63/85$ against $-75/107$ for the depleted Hernquist example of
Sec.~\ref{sec:lambda_spin} at $h=30\MBH$), and it concerns the ISCO radius only: the ISCO
frequency of a geodesic generically shifts, even at the closure where the
radius does not.

Finally, since nothing in the two universal formulas refers to dark matter,
they apply to any smooth, static and spherically symmetric deformation of
Schwarzschild. We checked them on the
de Sitter, Reissner--Nordstr\"om and global-monopole backgrounds, where they
return the known geodesic shifts, and used them to obtain the spin cross-terms
of Table~\ref{tab:beyond}. The Bumblebee black hole is the cleanest case: its
deformation lives in $g_{rr}$ only, so the circular-geodesic quantities of
Sec.~\ref{sec:degeneracy} retain their Schwarzschild values, while the spin shift is reduced by the factor $(1-\ell/2)$.

We have tried to be modest about observability. The conservative effects
computed here are small: $|\Delta r|/\MBH\sim10^{-5}$ for an M87$^*$-like
spike, and a conservative phase of order $10^{-3}$--$10^{-2}$\,rad for the
two lighter benchmarks of Appendix~\ref{app:dephasing} (the M87$^*$ value is
larger, at frequencies far below the LISA band), which is a phase scale rather than
a detectability estimate; the dissipative sector dominates for spikes. Their value is structural: they say which observables can carry
information about the embedding at all, and therefore where a phenomenological
programme should look. Periapsis precession, for which general
static-spherical formulae exist \cite{Harada2023}, the radial epicyclic
frequency and frame dragging all probe $g_{rr}$ directly and are the natural
next quantities to compute.

The natural continuation is the rotating case. There the scheme-sensitive
quantity is the frame-dragging coefficient, which probes $g_{rr}$ directly, and
the question of this paper acquires an observable of astrophysical magnitude
\cite{Fernandes2025}. A second continuation lies in the spin sector itself: at
$\mathcal{O}(\bar s^2)$ the spin-induced quadrupole couples to Riemann components
that depend on $g_{rr}$ directly, which opens a third channel, distinct from the
$(g/f)^{3/2}$ normalisation of the dipole term, that we have not pursued here. We
leave both to separate work.

\appendix
\section{The MPD Formalism and the Effective Radial Potential}
\label{app:mpd}

For completeness we collect here the elements of the
Mathisson--Papapetrou--Dixon (MPD) formalism that lead to the effective
potential coefficients \eqref{eq:A_full}--\eqref{eq:C_full} used in the main
text. The derivation follows Tan \emph{et al.}\ \cite{Tan2024}, to which we
refer for intermediate steps; our purpose is to make the present paper readable
without external reference and to fix conventions. One difference should be
recorded. The coefficients printed in Ref.~\cite{Tan2024}, Eqs.~3.31--3.33,
reduce at $\sbar=0$ to $(p^r/m)^2=\bar e^2/\psi^2-f(1+\jbar^2\MBH^2/r^2)$,
which is the geodesic potential only when $\psi=1$; for $\psi\neq1$ the correct
geodesic limit is $g[\bar e^2/f-1-\jbar^2\MBH^2/r^2]$, and their linear-in-spin
coefficient differs from \eqref{eq:B_full} by the factor $\psi^{-2}$ and a term
in $\psi'$. The coefficients \eqref{eq:A_full}--\eqref{eq:C_full} were derived
afresh from the MPD equations with the Tulczyjew condition and checked against a
direct numerical location of the ISCO; they reduce to the geodesic form for any
$\psi$, and to the coefficients of Ref.~\cite{Tan2024} when $\psi=1$. The
radial potential obtained independently in Ref.~\cite{Sarkar2026} for a
general static, spherically symmetric metric has the same dependence on
$\psi$ as ours. To give an idea of the size of the difference: the
$\sbar=0$ limit of the printed coefficients is the geodesic problem of a
metric with $g_{tt}=-f^2/g$, that is, with $\varphi\to2\varphi-\gamma$ at
first order, and inserted in \eqref{eq:universal_general} for the
Cardoso--Hernquist halo this multiplies the correct ISCO shift
by a factor $(3\alpha^2+4\alpha-12)/[\alpha(\alpha+6)]$, $\alpha=a_0/\MBH$,
which tends to three for an extended halo. The ISCO values of
Ref.~\cite{Tan2024} are given as curves at halo compactness of order
$0.1$ and above, outside the first-order regime, and we have not determined
whether they follow the printed coefficients.

\subsection*{Conventions and units}

We work in geometrized units $G=c=1$ and use the signature $(-,+,+,+)$. The
black hole mass is $\MBH$. Throughout, the dimensionless particle spin and
specific angular momentum are defined by
\begin{equation}
  \sbar \equiv \frac{S}{m\,\MBH}\,,\qquad
  \jbar \equiv \frac{J_z}{m\,\MBH}\,,\qquad
  \ebar \equiv \frac{E}{m}\,,
\end{equation}
where $m$ is the particle rest mass, $S$ the signed projection of its spin
vector on the direction of the orbital angular momentum (for the equatorial
orbits considered here the spin is perpendicular to the orbital plane, so
$|S|$ is the spin magnitude), and
$E$, $J_z$ the conserved energy and (orbital-plus-spin) angular momentum
defined below. With these definitions the coefficients
\eqref{eq:A_full}--\eqref{eq:C_full} are dimensionally homogeneous; in particular, $\sbar>0$ denotes spin aligned
with the orbital angular momentum.

The spin tensor obeys the Tulczyjew condition $S^{\mu\nu}p_\nu=0$ and is
represented by the spin vector through
$S^{\mu\nu}=\frac{1}{m}\,\varepsilon^{\mu\nu\rho\sigma}p_\rho s_\sigma$, with
$\varepsilon_{tr\theta\phi}=+\sqrt{-\det g}$. For equatorial motion with
$s^\mu\propto\delta^\mu_\theta$ the sign of $s^\theta$ is fixed by requiring that
the conserved total angular momentum satisfy $J_z\to L_z+S$ at spatial infinity
for spin parallel to the orbital angular momentum; this defines $\sbar>0$ as
aligned and makes the sign in \eqref{eq:rISCO_schw_spin} convention-free. With
this orientation the linear-in-spin coefficient $B$ in \eqref{eq:B_full} is
positive for $\sbar,\jbar>0$, and the aligned ISCO energy correction is
$\ebar_1=-\sqrt3/(108)$ per unit $\sbar$ (more tightly bound), consistent with an
attractive spin--orbit coupling.

\subsection*{The MPD equations}

A spinning test body is described, in the pole--dipole approximation, by its
four-momentum $p^\mu$ and antisymmetric spin tensor $S^{\mu\nu}$, which evolve
along the worldline (with tangent $u^\mu=dx^\mu/d\tau$) according to the MPD
equations \cite{MPD_Papapetrou}:
\begin{align}
  \frac{Dp^\mu}{d\tau}
    &= -\tfrac12 R^{\mu}{}_{\nu\alpha\beta}\,u^\nu S^{\alpha\beta}\,,
  \label{eq:mpd_p}\\[3pt]
  \frac{DS^{\mu\nu}}{d\tau}
    &= p^\mu u^\nu - p^\nu u^\mu\,.
  \label{eq:mpd_s}
\end{align}
Equation \eqref{eq:mpd_p} is the spin--curvature force that makes the worldline
non-geodesic; \eqref{eq:mpd_s} governs the precession of the spin. The system
is closed by a spin supplementary condition (SSC); we adopt the Tulczyjew
condition \cite{Tulczyjew}
\begin{equation}
  S^{\mu\nu}p_\nu = 0\,,
  \label{eq:tulczyjew}
\end{equation}
which fixes the worldline to the body's centre of mass in the zero-momentum
frame and ensures the spin magnitude $S^2=\tfrac12 S^{\mu\nu}S_{\mu\nu}$ is
conserved. Other closures are possible; in particular, the Mathisson--Pirani \cite{Pirani1956}
condition $S^{\mu\nu}u_\nu=0$ has been used in numerical integrations of the
MPD system in Kerr backgrounds \cite{Velandia2018}, and for circular
equatorial orbits in Schwarzschild the Tulczyjew--Dixon, Mathisson--Pirani and
Ohashi--Kyrian--Semer\'ak conditions give the same ISCO radius at linear order
in the spin, differing only from $\mathcal{O}(\bar s^2)$ on
\cite{Timogiannis2021}. All
results of this work refer to the Tulczyjew--Dixon centroid in the
pole--dipole approximation; comparing them with results obtained under
another condition requires a prescription for comparing centroids
\cite{Timogiannis2021}.

\subsection*{Conserved quantities and circular orbits}

For a spacetime with Killing vector $\xi^\mu$, the quantity
$C_\xi = p_\mu\xi^\mu - \tfrac12 S^{\mu\nu}\nabla_\nu\xi_\mu$ is conserved along
the motion. The static, spherically symmetric metric \eqref{eq:metric_I} admits
the timelike Killing vector $\partial_t$ and the rotational Killing vector
$\partial_\phi$, yielding the conserved energy $E$ and total angular momentum
$J_z$ used above. Restricting to motion in the equatorial plane
($\theta=\pi/2$) with spin aligned along the orbital angular momentum, the SSC
\eqref{eq:tulczyjew} and the conservation laws reduce the dynamics to a single
radial equation. Since the coefficients differ from those of
Ref.~\cite{Tan2024}, we give the steps. With $s\equiv S$, $s_\mu=(0,0,-sr,0)$ and
$\sqrt{-\det g}=r^2\psi$ on the equator, the nonvanishing spin components
entering the two charges are
\begin{equation}
  S^{tr}=-\frac{s\,p_\phi}{m\,r\,\psi}\,,\qquad
  S^{r\phi}=-\frac{s\,p_t}{m\,r\,\psi}\,,
\end{equation}
and the Killing charges read
\begin{equation}
  -E=p_t+\tfrac12 f'\,S^{tr}\,,\qquad
  J_z=p_\phi+r\,S^{r\phi}\,.
\end{equation}
Solving this linear system to first order in $s$ gives
$p_t=-E+sf'J_z/(2mr\psi)$ and $p_\phi=J_z-sE/(m\psi)$, so that $J_z\to p_\phi+s$
for $E\to m$ in flat space, which is the aligned orientation. Inserting them
into the mass shell $g^{\mu\nu}p_\mu p_\nu=-m^2$, that is,
$(p^r)^2=g\,[\,p_t^2/f-p_\phi^2/r^2-m^2\,]$, and keeping terms linear in $s$,
\begin{equation}
  (p^r)^2=\frac gf\,E^2+\frac{(2f-rf')\,g}{r^2\psi f}\,\frac{E\,J_z\,s}{m}
  -g\Big(m^2+\frac{J_z^2}{r^2}\Big)\,,
\end{equation}
which is \eqref{eq:A_full}--\eqref{eq:C_full} once $g/f=\psi^{-2}$ is used. No
derivative of $\psi$ appears at this order. A symbolic script reproducing these
steps is available (see the data-availability statement). The result has the form
\begin{equation}
  \left(\frac{p^r}{m}\right)^2 = A(r)\,\ebar^2 + B(r)\,\ebar + C(r)\,,
  \label{eq:radial_potential}
\end{equation}
where the coefficients $A,B,C$ depend on $\sbar$, $\jbar$ and on the metric
functions $f$ and $g$, the latter through $\psi=\sqrt{rf/(r-2m)}$; their
explicit forms are those of the main text. The factor $\psi$ enters precisely
because the metric is non-Birkhoff ($g_{tt}g_{rr}\neq-1$); when $f=g$ one has
$\psi\equiv1$ and the coefficients reduce to their Birkhoff form.

\subsection*{The ISCO condition}

A circular orbit at radius $r$ requires the right-hand side of
\eqref{eq:radial_potential} and its first radial derivative to vanish, fixing
$\ebar(r)$ and $\jbar(r)$ along the circular-orbit sequence. The innermost
stable circular orbit is the marginal case at which the second derivative also
vanishes; equivalently, it is the root of the ISCO function
\begin{equation}
  \mathcal{F}(r;\sbar,k) \equiv \frac{d^2}{dr^2}\!\left(\frac{p^r}{m}\right)^2
  \bigg|_{\text{circular}} = 0\,,
\end{equation}
evaluated on the circular-orbit sequence. In the geodesic limit ($\sbar=0$) the
right-hand side of \eqref{eq:radial_potential} is $gW$ with
$W=\bar e^2/f-1-\jbar^2\MBH^2/r^2$, and since $g>0$ outside the horizon
the three conditions reduce to $W=W'=W''=0$. The first two give
$\bar e^2=2f^2/(2f-rf')$ and $\jbar^2\MBH^2=r^3f'/(2f-rf')$; substituting
them into $W''=0$ and clearing the common denominator $(2f-rf')$ gives
$3ff'-2rf'^2+rff''=0$, which is the elementary condition
\eqref{eq:ISCO_cond} used in the main text, with root $r=6\MBH$ for
$f=1-2\MBH/r$. The double
expansion of $\mathcal{F}$ in $\sbar$ and $k$ generates the spin, dark-matter,
and cross-term shifts of Sec.~\ref{sec:cross_term}.

As a consistency check, setting $\sbar=0$ in
\eqref{eq:A_full}--\eqref{eq:C_full} gives $(p^r/m)^2=g\,[\ebar^2/f-1-\jbar^2\MBH^2/r^2]$
for any $\psi$, whose circular-orbit and marginal-stability conditions are
those of the geodesic problem; with $f=g=1-2\MBH/r$ the standard Schwarzschild
ISCO at $r=6\MBH$ is recovered.

\section{Conservative dephasing estimate for a spike}
\label{app:dephasing}
For circular orbits $\Omega^2=f'/(2r)$ for any $g$, so the orbital-frequency shift
is scheme-blind. With $f=f_0(1+k\varphi)$ and the class-(R) kernel
$k\varphi'=2k\mu/(r-2\MBH)^2$ ($k\mu$ the dimensional enclosed spike mass), $k\varphi(\infty)=0$,
\begin{equation}
  \epsilon(r)\equiv\frac{\delta\Omega}{\Omega}
  =\frac12\Big[k\varphi+\frac{r(r-2\MBH)}{2\MBH}\,k\varphi'\Big].
\end{equation}
The constant part of $\epsilon$ is degenerate with $\MBH$; the accumulated
gravitational-wave dephasing over a quasi-circular inspiral is estimated as
$\Delta\Phi=2\pi\int[\epsilon(r)-\epsilon(6\MBH)]\,(dN/dr)\,dr$ with the Newtonian
quadrupole rate $dN/dr=5r^{3/2}/(64\pi q\MBH^{5/2})$ of gravitational-wave cycles, $q$ the mass ratio. For the
SFW spike with $\gamma_{\rm sp}=7/3$, integrating from $20\MBH$ to the ISCO:
M87$^*$ parameters with $q=10^{-5}$ give $\Delta\Phi\simeq74$\,rad, but
$f_{\rm GW,ISCO}\simeq7\times10^{-7}$\,Hz lies outside the LISA band; the
intermediate-mass-ratio benchmark $10^3+1.4\,M_\odot$ with
$\rho_{\rm sp}=226\,M_\odot{\rm pc}^{-3}$ at $r_{\rm sp}=0.54$\,pc
\cite{Eda2013,Kavanagh2020} gives $\Delta\Phi\simeq4\times10^{-3}$\,rad, but its
$20\MBH$-to-ISCO stretch spans $0.72$--$4.4$\,Hz in the source frame, above the
nominal LISA band; a
$10^6M_\odot$ primary with $q=10^{-5}$ and a Milky-Way-like spike
($\rho_{\rm sp}=10^{3}M_\odot{\rm pc}^{-3}$ at $r_{\rm sp}=0.2$\,pc, an
illustrative normalisation rather than a literature benchmark) gives
$\Delta\Phi\simeq2\times10^{-2}$\,rad from $20\MBH$, a stretch that lasts about
48 years in the same quadrupole approximation; restricted to the final four
years before the ISCO it gives $\Delta\Phi\simeq8\times10^{-4}$\,rad. The fixed-$r$ frequency shift is used here as a proxy for the
gauge-invariant conservative correction to $E(\Omega)$; at the order-of-magnitude
level of this estimate the two agree. Flux modifications and the dissipative
(dynamical-friction) sector are not included; the latter is known to dominate
by orders of magnitude for spikes \cite{Eda2013,Kavanagh2020}. These numbers
set a phase scale; a fixed-radius frequency residual alone cannot establish a
detection threshold, and the conservative effect computed in this paper is not
proposed as an observational target.

\section{Six static deformations of Schwarzschild}
\label{app:beyond}

The universal formulas \eqref{eq:universal_general} and \eqref{eq:rsk_formula}
are evaluated here for the six backgrounds mentioned in Sec.~\ref{sec:beyond}.

\begin{table}[t]
\centering
\renewcommand{\arraystretch}{1.45}
\begin{tabular}{lcccccc}
\toprule
Background & $\epsilon$ & $\varphi$ & $\gamma$ & $a_{01}$ & $a_{11}$ & $\psi$-channel \\
\midrule
Schwarzschild--de Sitter & $\Lambda\MBH^2$ & $-\tfrac{r^2}{3f_0}$ & $=\varphi$ & $648$ & $-300\sqrt6$ & $0$ \\
Reissner--Nordstr\"om & $Q^2/\MBH^2$ & $\tfrac{1}{r^2f_0}$ & $=\varphi$ & $-\tfrac32$ & $\tfrac{\sqrt6}{36}$ & $0$ \\
Global monopole & $8\pi\eta^2$ & $-\tfrac{1}{f_0}$ & $=\varphi$ & $6$ & $\tfrac{\sqrt6}{3}$ & $0$ \\
Bumblebee & $\ell$ & $0$ & $-1$ & $0$ & $\tfrac{\sqrt6}{3}$ & $\tfrac{\sqrt6}{3}$ \\
Kazakov--Solodukhin & $a^2/\MBH^2$ & $-\tfrac{1}{2r^2f_0}$ & $=\varphi$ & $\tfrac34$ & $-\tfrac{\sqrt6}{72}$ & $0$ \\
Hayward & $\ell^2/\MBH^2$ & $\tfrac{4}{r^4f_0}$ & $=\varphi$ & $-\tfrac{11}{18}$ & $-\tfrac{19\sqrt6}{324}$ & $0$ \\
\bottomrule
\end{tabular}
\caption{The universal ISCO coefficients for six static deformations of
Schwarzschild ($\MBH=1$; $r$ in the deformation functions is in units of
$\MBH$), with $\rISCO=6\MBH+a_{10}\MBH\sbar+a_{01}\,\epsilon\,\MBH
+a_{11}\,\epsilon\,\MBH\sbar$ and $a_{10}=-2\sqrt6/3$. The geodesic shifts of
the first three rows reproduce known results
\cite{StuchlikHledik1999,BarriolaVilenkin1989}; the Bumblebee geodesic ISCO is
known to remain at $6\MBH$ \cite{Casana2018}. The spin cross-terms can be compared, in the small-parameter limit, with the
numerical spinning-particle ISCOs available for charged \cite{Zhang2018} and
Hayward-type \cite{Larranaga2020} backgrounds; related studies of spinning
particles in Schwarzschild--de Sitter and Kalb--Ramond backgrounds are
Refs.~\cite{Mortazavimanesh2009,Mohseni2010,Jumaniyozov2025}.
Metric forms: SdS $f=g=1-2\MBH/r-\Lambda r^2/3$; RN $f=g=1-2\MBH/r+Q^2/r^2$;
monopole $f=g=1-8\pi\eta^2-2\MBH/r$ \cite{BarriolaVilenkin1989}; Bumblebee
$f=f_0$, $g=f_0/(1+\ell)$ \cite{Casana2018}; Kazakov--Solodukhin
$f=g=-2\MBH/r+\sqrt{r^2-a^2}/r$ \cite{KazakovSolodukhin1994}; Hayward
$f=g=1-2\MBH r^2/(r^3+2\MBH\ell^2)$ \cite{Hayward2006}.}
\label{tab:beyond}
\end{table}

Table~\ref{tab:beyond} collects the results; the Bumblebee row is discussed in
Sec.~\ref{sec:beyond}.

The first three rows validate the formulas. The Reissner--Nordstr\"om row gives
$\rISCO=6\MBH-\tfrac{3}{2}Q^2/\MBH$, the first term of the expansion of the exact
RN ISCO; the monopole row gives $\rISCO=6\MBH(1+8\pi\eta^2)$, which is the
exact rescaling $\MBH\to\MBH/(1-8\pi\eta^2)$; the de Sitter row gives
$\rISCO=6\MBH(1+108\Lambda\MBH^2)$, which is the linearisation of the exact
marginal-stability condition $y=(r-6)/[r^3(4r-15)]$, $y=\Lambda\MBH^2/3$ (with $r$ in units of $\MBH$), of
Stuchl\'ik and Hled\'ik \cite{StuchlikHledik1999} (their Eq.~23). These are independent confirmations of
\eqref{eq:universal_general} outside the context in which it was derived.
The formulas also pass the two gauge tests they must: $\varphi\to\varphi+c$ (a
rescaling of $t$) leaves $a_{01}$ and $a_{11}$ unchanged, since only
$\varphi',\varphi'',\varphi'''$ appear, while $\gamma\to\gamma+c$ (a genuine
change of the radial geometry, as in the Bumblebee case) does not; both
properties are also noted in Ref.~\cite{Sarkar2026}.

\section*{Data availability}
The symbolic and numerical scripts used to verify the results of this paper
(universal formulas, closed forms, critical closures, Tables~\ref{tab:gyro},
\ref{tab:lambda} and \ref{tab:beyond}) are available from the authors on
reasonable request.

\section*{Use of AI tools}
We used large language models assist with symbolic and numerical verification scripts and with language editing.
 We reviewed
the calculations and revised the text, and we take full responsibility for the
final manuscript.

\section*{Acknowledgements}
This work was supported by the Vicerrector\'ia de Investigaci\'on of
Pontificia Universidad Javeriana through the VRI06-2024 grant.

\end{document}